\documentclass[groupedaddress,superscriptaddress,reprint,nofootinbib,amsmath,amssymb,aps,physrev,floatfix]{revtex4-2} 
\pdfoutput=1
\usepackage[T1]{fontenc}
\usepackage[utf8]{inputenc}
\usepackage{newtxtext}
\usepackage[libertine]{newtxmath}
\usepackage{xcolor}
\usepackage{graphicx}
\usepackage[normalem]{ulem}

\usepackage[citecolor=blue,colorlinks=true,pdfusetitle,pdfauthor={Michio Tateno, Omar Saleh},pdfsubject={},pdfkeywords={Phase separation, pattern formation, chemical reaction}]{hyperref}

\AtBeginDocument{\renewcommand{\selectlanguage}[1]{}}
\begin{document}
\title{Two-dimensional confinement governs the size evolution of in-vitro biomolecular droplets}

\author{Michio Tateno}
\email[Correspondence email address: ]{mtateno@ucsb.edu}
\affiliation{Materials Department, University of California Santa Barbara, Santa Barbara, California 93106, USA}

\author{Youxing Xu}
\affiliation{Physics Department, University of California Santa Barbara, Santa Barbara, California 93106, USA}

\author{Sam Wilken}
\affiliation{Materials Department, University of California Santa Barbara, Santa Barbara, California 93106, USA}
\affiliation{Department Chemie, Johannes Gutenberg University, Mainz 55122, Germany}

\author{M. Cristina Marchetti}
\affiliation{Physics Department, University of California Santa Barbara, Santa Barbara, California 93106, USA}

\author{Omar A. Saleh}
\email[Correspondence email address: ]{saleh@ucsb.edu}
\affiliation{Materials Department, University of California Santa Barbara, Santa Barbara, California 93106, USA}
\affiliation{Physics Department, University of California Santa Barbara, Santa Barbara, California 93106, USA}

\date{\today} 

\begin{abstract}
Biomolecular droplets (`condensates') in laboratory experiments tend to grow in size over time, but their growth is often substantially slower than predicted by classical coarsening models, which yield power-law exponents of $-1$ and $1/3$ for, respectively, the droplet number density $N$ and mean radius $\langle R \rangle$. The physical origin of this longstanding discrepancy has remained unclear. Here, we show that it can be explained by a simple geometric effect: when droplets sediment onto a substrate, their Brownian motion is confined to two dimensions (2D) while individual droplets retain a 3D shape (typically spherical). Through experiments, simulations, and theory, we demonstrate that this dimensional mismatch fundamentally alters growth dynamics. Specifically, $N$ and $\langle R \rangle$ exhibit slower power-law exponents of, respectively, approximately $-0.6$ and $0.2$, while the droplet-size distribution becomes nearly symmetric, in contrast to the positively skewed distribution predicted for the classical 3D theory. Our findings establish a framework for understanding the effects of geometric confinement on droplet-size statistics, with relevance to a wide range of experimental and industrial settings where droplets are large enough to appreciably sediment. Particularly, our results show that slower-than-classical growth typically observed in microscopy-based condensate experiments need not indicate anomalous mobility or additional coarsening mechanisms.
\end{abstract}

\maketitle

Dynamic morphologies driven by phase separation emerge in a wide range of natural phenomena~\cite{onuki2002phase,desai2009dynamics}, including gas-liquid coexistence, low-molecular-weight liquid mixtures, metallic alloys, and soft-matter and biomolecular systems.
Quantitatively understanding and classifying the statistical behavior of these processes is crucial not only for fundamental physics, but also for industrial processes that utilize phase separation. 
Particularly over the past decade, the influence of phase-separated biomolecular droplets (`condensates') on intracellular processes and functions has become evident; consequently, characterizing the growth rates of these droplets~\cite{ berry2015rna,style2018liquid,lee2021chromatin,agarwal2022growth,hochmair2022molecular,munoz-gil2022stochastic,wilken2023spatial,
chen2024fractal,banerjee2024interplay,von_hofe2025multivalency,lee2025transmembrane,li2025modeling,sundararajan2026enzymatically,xia2025chromatin,chen2025endogenous,tateno2026diffusive,chen2026entripic} 
and their size distributions
~\cite{brangwynne2011active,berry2015rna,style2018liquid,caragine2019nucleolar,
folkmann2021regulation,lee2021chromatin,agarwal2022growth,kar2022phase,hochmair2022molecular,munoz-gil2022stochastic,wilken2023spatial,valdes-garcia2023effect,tortora2023hp1-driven,banerjee2024interplay,chen2024fractal,amico2024scale,von_hofe2025multivalency,lee2025transmembrane,li2025modeling,sundararajan2026enzymatically,xia2025chromatin,chen2025endogenous,tateno2026diffusive,chen2026entripic} has emerged as a central topic, with relevance to various fields such as biochemistry, life sciences, and medicine~\cite{berry2018physical,alberti2021biomolecular, pei2025transcription, chin2025dynamic}.

The coarsening laws of phase-separated droplets were established over the last century to be dominated by two major mechanisms: Ostwald ripening~\cite{lifshitz1961kinetics,Wagner1961TheorieDA,yao1993theory,baldan2002review} and coalescence driven by Brownian motion (‘coagulation')~\cite{smoluchowski1916drei,binder1976statistical}.
When the droplet surface tension is low, which is relevant to biomolecular droplets, coalescence dominates~\cite{berry2015rna,tateno2026diffusive}.
The dynamics are then expected to follow Smoluchowski's coagulation model, which predicts a power-law behavior for both the average droplet radius, $\langle R \rangle \propto t^{1/3}$, and the number density of droplets, $N \propto t^{-1}$.

Experimental verification of the Smoluchowski exponents for biomolecular droplets are rather limited~\cite{munoz-gil2022stochastic, agarwal2022growth, chen2024fractal, berry2015rna, hochmair2022molecular}, with some literature suggesting that the growth rate appears to slow down at long time scales~\cite{von_hofe2025multivalency,wilken2023spatial,munoz-gil2022stochastic,sundararajan2026enzymatically,banerjee2024interplay,hochmair2022molecular}. 
In this context, it is important to note that the classical coagulation law assumes that the spherical liquid droplets are dispersed in, and can diffuse within, three-dimensional (3D) space (i.e. a dimension of droplet embedding of $d_p=3$). 
Light-scattering experiments provide an optimal means to quantify droplets in 3D, and such measurements on various systems such as oil-water dispersions and polymer or colloidal solutions have quantitatively confirmed the Smoluchowski exponents in that geometry (see, e.g., Refs.~\cite{chou1979phase,kubota1992kinetics,perrot1994nucleation,verhaegh1996fluid,onuki2002phase}.)

\begin{figure*}
\centering
\includegraphics[width=0.85\textwidth]{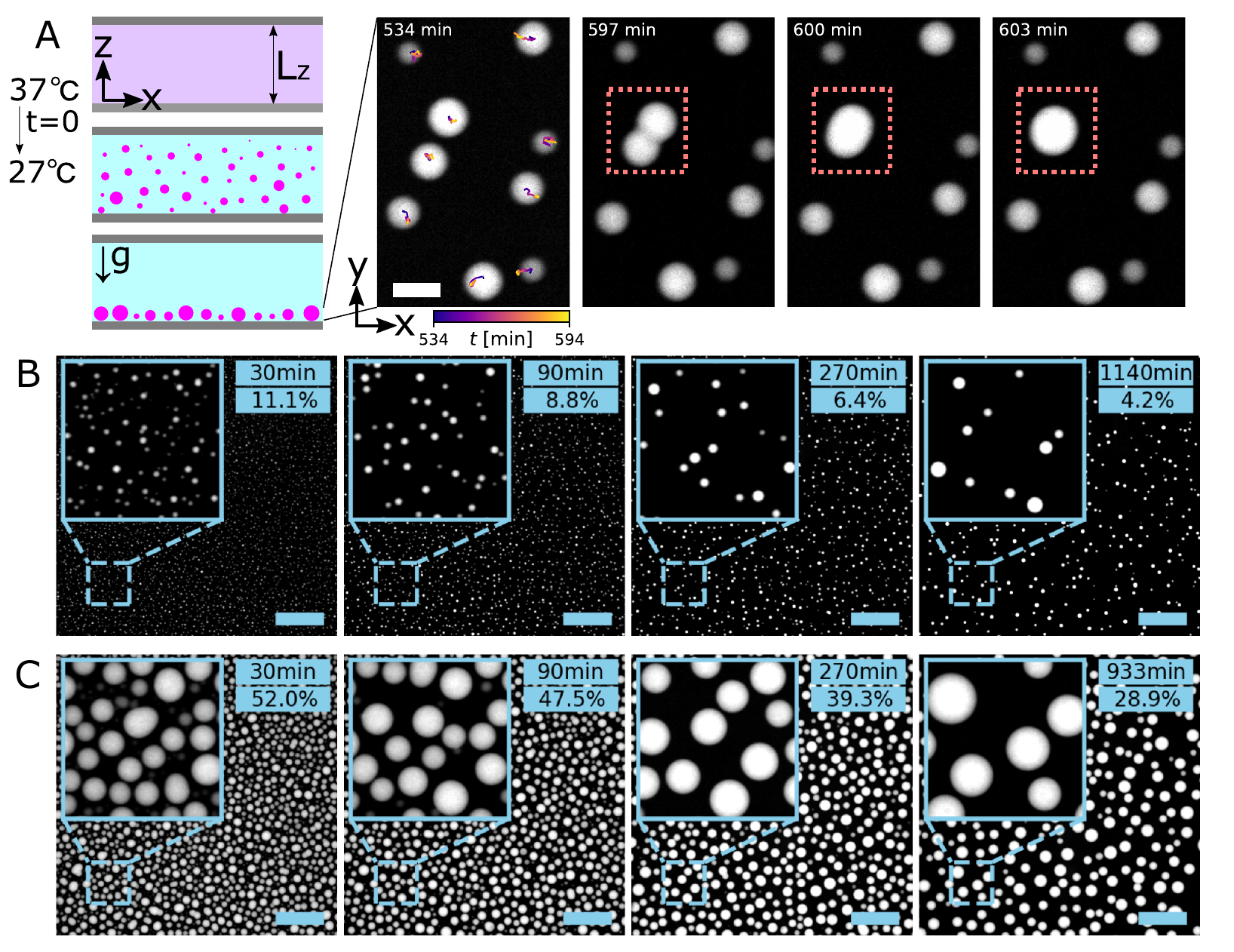}
\caption{{\bf Experimental imaging of condensate growth.}  
({\it A}) Schematic of experimental protocol: 
Solutions containing phase-separating DNA nanostars are prepared in a flow cell at 37°C, above the melting temperature ($\approx$32°C). Confocal microscopy observation begins at $t = 0$, immediately after the sample is quenched to 27°C. 
Upon quenching, droplets form and sediment to create a 2D array on the glass substrate (as sketched on the left), subsequently undergoing coarsening via a collision-coalescence process driven by Brownian motion (right images: droplets overlaid with Brownian trajectories, with a coalescing pair highlighted). Scale bar: $20~\mu \text{m}$. 
({\it B},{\it C}) Fluorescent micrographs of DNA droplet patterns for ({\it B}) $(\phi_v, L_z)=(1.8\%, 30\mu\text{m})$ and ({\it C}) $(8.2\%, 127 \mu\text{m})$. Scale bar: $200~\mu \text{m}$. Inset: A close-up of the outlined region. The two labels in the upper right on each micrograph indicates the time $t$ and the area fraction $\phi_a$. 
These two conditions illustrate the broad range of total droplet volumes (proportional to $\phi_v L_z$) over which we investigate the statistical laws of droplet growth. These microscopy images are analyzed to extract the number, size, and spatial distribution of droplets during coarsening.
}
\label{fig:fig1}
\end{figure*}

By contrast, there are many materials and biomolecular geometries where the droplets are not free to diffuse in 3D, but rather confined to a lower dimension~\cite{setru2021hydrodynamic,morin2022sequence,mangiarotti2024biomolecular}. Notably, many recent experiments study biomolecular droplets in \emph{in vitro}, reconstituted contexts, and rely on microscopic imaging~\cite{berry2015rna,folkmann2021regulation,agarwal2022growth,
kar2022phase,hochmair2022molecular,munoz-gil2022stochastic,
wilken2023spatial,valdes-garcia2023effect,tortora2023hp1-driven,chen2024fractal,amico2024scale,von_hofe2025multivalency,li2025modeling,sundararajan2026enzymatically,chen2025endogenous,tateno2026diffusive,chen2026entripic}.
Diffraction limitations then require the droplets to be at least a micron in size to be imaged.
At this scale, and given the droplet/solvent density difference, the droplets will sediment within minutes to the bottom of their container (typically a flat microscope slide). Subsequent coarsening processes are then significantly influenced by their confinement to a 2D substrate ($d_p=2$).
Despite the simplicity of the problem—namely, the near-equilibrium phase-separation dynamics of a single-component system—the influence of this geometric constraint on Brownian coarsening has yet to be systematically integrated or explained.

In this paper, we provide experimental evidence that Brownian coarsening during phase separation on a 2D substrate follows a size statistics that quantitatively differ from the classical Smoluchowski predictions. 
Using long-term imaging of the coarsening of DNA droplets, encompassing a wide range of concentrations, we find that the mean droplet size and the droplet number are governed approximately by power-law exponents of 0.2 and -0.6, respectively. These values differ from the classic exponents of 1/3 and -1. Further, the droplet size distribution obeys a universal scaling function with a nearly symmetric shape, deviating from the right-skewed form characteristic of classical Smoluchowski prediction. Through both analysis of a modified Smoluchowski equation, and corresponding Brownian dynamics simulations, we demonstrate that the interplay between the droplets' 2D diffusion and 3D mass conservation fully reconcile this discrepancy. 
Our work thus shows that geometry alone can tune droplet growth rate, and so will serve as a benchmark for determining whether droplet behavior in complex environments can be attributed to dimensional effects, or to other mechanisms. These results are broadly applicable to situations commonly present in experimental observations of bio-/soft-matter droplets, and fill a gap between recent research on biomolecular condensates and classical physical understanding of phase separation dynamics.

\begin{figure*}
\centering
\includegraphics[width=1.\textwidth]{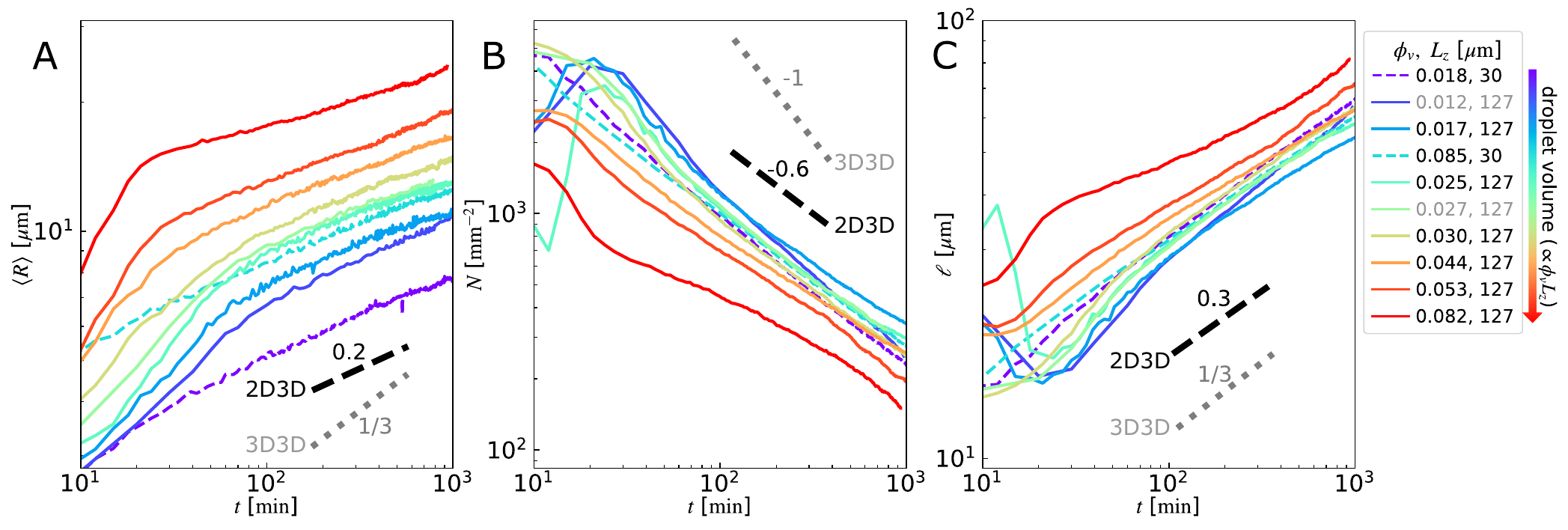}
\caption{{\bf Time evolution of droplet size, number, and spacing during Brownian coarsening.} Late-time power-law behaviors are observed for ({\it A}) the mean radius $\langle R \rangle$, ({\it B}) the number of droplets per area $N$, and ({\it C}) the characteristic length of droplet spacing $\ell$. 
Results for ten independent trajectories with various combinations of $(\phi_v, L_z)$ are displayed. Each curve reports the results of a single experimental run. Given the large number of droplets per run ($\approx 1000$), the statistical uncertainties of the reported averages are insignificant. The black dashed line represents a rough estimate of the experimental results based on a power law, while the gray dotted line indicates the prediction for the standard 3D Brownian coarsening. Corresponding simulation results are shown in SI Fig.~S6.
 In the legend, labels in black and gray correspond to substrates coated with PAM and PEG, respectively; no difference is observed based on surface treatment.}
\label{fig:fig2}
\end{figure*}

\section*{Results}
\subsection*{Characterization of coarsening rate}
We used confocal microscopy to track the time evolution of the sizes of thousands of DNA droplets dispersed on a 2D non-adhesive substrate. 
The droplets are composed of DNA nanostars, which serve as an experimentally-accessible model system that reproduces key material properties of biomolecular condensates such as interfacial tension and viscosity~\cite{biffi2013phase,fernandez2018microrheology,jeon2018salt,jeon2020sequence,sato2020sequence}. 
The typical melting temperature of these droplets was approximately $\approx 32$\textdegree{}C. We enclosed samples in a homogeneous single-phase state at $37$\textdegree{}C in a flow cell with a z-direction gap width of $L_z =30$ or $127~\mu \text{m}$, then quenched the temperature to $27$\textdegree{}C at time $t=0$. Droplets then formed in the bulk and sedimented onto the substrate (Fig.~\ref{fig:fig1}{\it A}).
The substrate was coated with polyacrylamide (PAM)~\cite{lau2009condensation} or polyethylene glycol (PEG)~\cite{gidi2018efficient}, and the droplets did not exhibit adhesion to the substrate, instead undergoing Brownian motion in the plane, leading to coarsening through collision and coalescence. 
This process was tracked for 16-20 hours using confocal microscopy; examples of the time evolution of the 2D droplet pattern are shown in Figs.~\ref{fig:fig1}{\it B} and {\it C}, where the growth of droplet size is clearly visible. Importantly, the droplets exhibited no substrate wetting, and negligible pinning, as evidenced by their freely diffusive motion. 
This experiment was repeated over a wide range of the condensed-phase volume fraction, $\phi_v = 1.2\%-8.5\%$, by varying the total concentration of DNA nanostars (see Fig.~S1). 
The radius $R$ and position $(X, Y)$ of all droplets were identified through image analysis. More detailed explanations of sample preparation and measurement are provided in the Methods section and Supplementary Information (SI) Sections 1 and 2~\cite{SI}.

From the microscope images, we measured the mean droplet radius $\langle R \rangle$ vs. time, across the various experimental conditions; see Fig.~\ref{fig:fig2}{\it A}. Each curve is obtained from a single experimental run, each comprising $\approx 1000$ droplets (Fig.~\ref{fig:fig2}{\it B}).  
At late times, all the trajectories exhibited similar power-law growth, $\langle R \rangle \propto t^\nu$ with approximately $\nu=0.2$ (quantitative estimates of the exponents for each experimental run are provided in SI Sect. 3~\cite{SI}). 
This persisted for up to two decades, and diverges from the classic $1/3$ law for coalescence~\cite{smoluchowski1916drei,binder1976statistical}. The faster slope observed at early times is due to the effect of droplet sedimentation onto the substrate in the initial stages of the experiment; 
Using the terminal sedimentation velocity $v_{\mathrm{sed}} = 2 \Delta \rho g R_c^2 / 9\eta$ (where $\eta$ is the water viscosity and $g$ is the gravitational acceleration), the timescale required for complete sedimentation is estimated as $t_{\mathrm{sed}} = L_z / v_{\mathrm{sed}} \approx 10$ and $40~\mathrm{min}$ for thin ($L_z = 30~\mu\mathrm{m}$) and thick ($127~\mu\mathrm{m}$) flow cells, respectively, which is consistent with the observed crossover times. 
Here, $R_c \approx 2.1~\mu\mathrm{m}$ is the critical radius above which the effect of sedimentation becomes significant, defined by the balance between the droplet radius and the gravitational length, $R_c = z_c(R_c)$, where $z_c(R) \equiv \frac{3 k_B T}{4\pi \Delta \rho g R^3}$ ($k_B$: Boltzmann constant) and $\Delta \rho \approx 5~\mathrm{kg/m}^3$ is the typical mass density difference between the dense and dilute phases of DNA nanostar systems used~\cite{jeon2018salt}.

Image analysis also allowed us to quantify the trajectories of the droplet number density, $N$ (Fig. \ref{fig:fig2}{\it B}). After an early period governed by sedimentation dynamics, we found $N$ to decay at late times as a power-law with exponent $\approx -0.6$. This is slower than the $-1$ exponent predicted by the classic coagulation model. 
That said, it is consistent with the behavior of $\langle R\rangle$, since condensed-phase volume is conserved at late stages of coarsening: $N\langle R\rangle^{d_m} = \mathrm{const.}$ implies $ N \propto t^{-d_m \nu}$, with $d_m\nu = 0.6$, given the dimension of mass conservation $d_m=3$. 

A direct implication of the $N\propto t^{-0.6}$ scaling is that the interdroplet spacing, $\ell \propto N^{-1/d_p}$ (where $d_p = 2$ is the dimension of the droplet pattern), exhibits a different power-law exponent than the $\nu \approx 0.2$ that defines $\langle R \rangle$: particularly, we have $\ell \propto t^{\lambda}$ with $\lambda \approx 0.3$ (Fig. \ref{fig:fig2}{\it C}).
This contrasts with the dynamics of 3D droplet patterns, where $\lambda$ coincides with $\nu$. 
The differing dynamics of $\langle R\rangle$ and $\ell$ can be visualized in that the area fraction of the droplet pattern, $\phi_a$, monotonically decreased with time (insets, Figs.~\ref{fig:fig1}~{\it B} and {\it C}).
The examples shown correspond to the extrema of total droplet volume ($\propto \phi_v L_z$), from $(\phi_v, L_z) = (1.8\%,30\mu\mathrm{m})$ to $(8.5\%, 127\mu\mathrm{m})$, and demonstrate that our experiments covered a wide range of area fractions,  $\phi_a = 4-52\%$.

\begin{figure}
\centering
\includegraphics[width=0.48\textwidth]{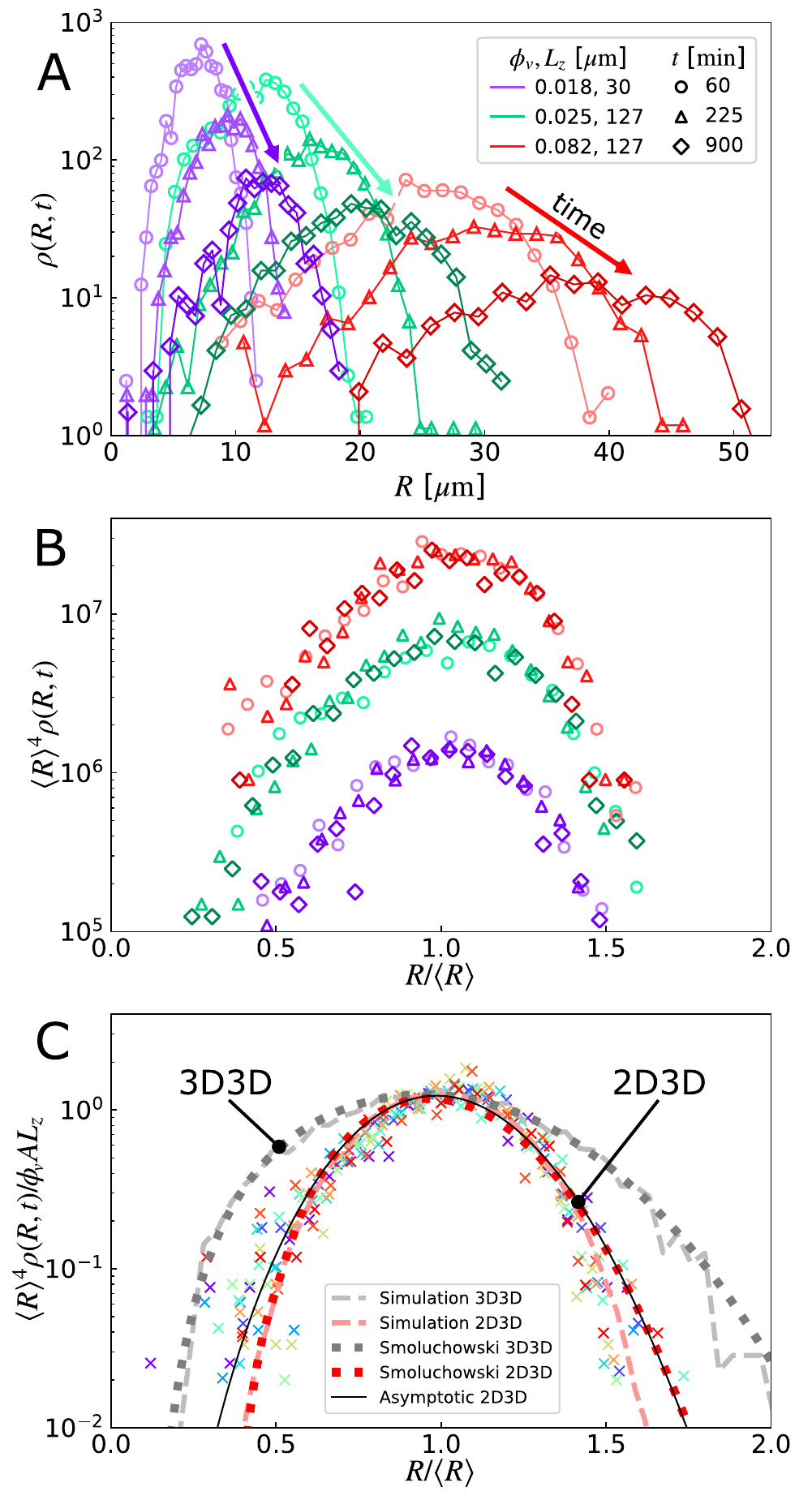}
\caption{{\bf Dynamic scaling of droplet size distributions.} 
({\it A}) Distribution of droplet radii $\rho(R,t)$. The results for three time points after sedimentation ($t=60, 225$ and $900~\text{min}$) are shown for three independent trajectories. 
({\it B}) Dynamic scaling plot of $R/\langle R \rangle$ vs. $\langle R \rangle^{d_m+1} \rho(R,t)$ for the radius distributions, $\rho$, shown in panel {\it A}. 
({\it C}) Comparison of scaling function among experiment, simulation and theory. The scaling function of $\rho$ normalized by the total mass of the liquid phase ($\phi_v A L_z$) is plotted against normalized radius for experiments using various volume fractions ($\phi_v = 1.2\%-8.5\%$), spacers ( $L_z=30\mu \text{m}$ and $127\mu \text{m}$), and substrate coatings (PEG and PAM); the same color code is used as in Fig.~\ref{fig:fig2}. Data from all experiments collapses onto the same scaling function. The time point $t$ is set as $t=900$ min. 
Dashed and dotted lines indicate scaled distributions obtained from Brownian dynamics simulations and numerical solutions of Smoluchowski equations, respectively. Results for $(d_p, d_m)=(3,3)$ and $(2,3)$ cases are shown. For the $(2,3)$ case, an approximate closed form obtained from the asymptotic behavior of Smoluchowski's equations~\cite{sholl1996late,white2025solid} is shown as the black solid line (see Methods).
}
\label{fig:fig3}
\end{figure}

\subsection*{Universality of the droplet size distribution}
To further investigate the coarsening behavior, we analyzed the evolution of the droplet radius distributions, $\rho(R,t)$.
Across all conditions, droplet size increases with time and droplet number decreases (as visible in the images Figs.~\ref{fig:fig1}~{\it B} and {\it C}), thus the size distribution $\rho$ shifts with time downwards to smaller numbers, and rightwards to larger sizes (Fig.~\ref{fig:fig3}{\it A}). 

Coarsening processes driven by phase separation often obey self-similarity in the droplet statistical distributions over time. 
This ‘dynamic scaling' law can be expressed, for $d_m$-dimensional mass conservation, by relating $\rho$ to a time-independent normalized size distribution, $f(R/\langle R\rangle)$~\cite{onuki2002phase,desai2009dynamics}:
\begin{equation}
\rho(R,t) = f(R/\langle R \rangle)/\langle R \rangle^{d_m +1}. 
\label{eq:rho_scaling}
\end{equation}
The time dependence is implicit on the right side of this equation through the behavior of the mean radius, $\langle R\rangle =\langle R(t)\rangle$. The $\langle R \rangle^{d_m+1}$ term enforces the conservation of total droplet volume, i.e. that the $d_m$-th moment of $\rho$ is a constant.

Eq.~\ref{eq:rho_scaling} predicts that, for a given experimental condition, 
the radius distributions from different times should collapse when normalized by experimentally accessible parameters ($\langle R\rangle^{d_m+1} \rho$ vs. $R/\langle R\rangle$). This indeed occurs across all time points for each experimental condition (Fig.~\ref{fig:fig3}{\it B}).
This validates the dynamic scaling ansatz, i.e. the existence of a time-independent distribution $f$, for this particular system. 

Inspection of Fig.~\ref{fig:fig3}{\it B} indicates that the three plotted distributions have the same shape, and are shifted vertically only by differing values of the amplitude.
This suggests that $f$ is not just time independent, but also independent of the amount of condensed phase present in the system (‘mass independent').
To test this, we assumed that the amplitude was fixed by the total condensed-phase volume, $\phi_vAL_z$, where $A$ is the area of the microscope image, and used this to further re-scale $\rho$.
The resulting ‘doubly' normalized droplet size distributions (i.e. re-scaled both for time and mass) collapsed across all times for all experimental conditions (Fig.~\ref{fig:fig3}{\it C}). 
The universality of $f$ observed here, as controlled by coalescence-driven coarsening, differs from that which arises when Ostwald ripening is dominant, in which $f$ is time-, but not mass-, independent. Specifically, Ostwald processes cause $f$ to widen with $\phi_v$~\cite{yao1993theory,baldan2002review}. 
While there are many examples of analyses based on dynamic scaling (see, e.g.,  Refs.~\cite{lee2021scaling,von_hofe2025multivalency}), to our knowledge, our work marks the first time that the collapse of radius distributions has been confirmed across a wide range of droplet volume fractions (Figs.~\ref{fig:fig1}{\it B} and {\it C}).

To verify that our observations are system-agnostic, we conducted measurements using an electrostatically-stabilized `complex-coacervate' system of a cationic disordered protein, protamine, mixed with a small molecule anion, citrate~\cite{kim2019upper,sing2020recent}. Thermal quenches of this system also led to sedimented droplets that coarsened with time, and yielded power-law exponents for $\langle R \rangle$, $N$, and $\ell$ (SI Figs.~S4{\it A}--{\it C}) that were consistent with those of the DNA droplets (Figs.~\ref{fig:fig2}{\it A}--{\it C}). The coacervate droplet size distributions exhibited data collapse (SI Fig.~S4{\it D}) in the same manner as the DNA droplets (Fig.~\ref{fig:fig3}{\it C}). The primary difference was in the shorter onset time ($t_{\mathrm{sed}}$ on the order of a few minutes) required to establish a 2D droplet layer at the bottom substrate. This accelerated sedimentation arises from a mass density difference $\Delta \rho$ in the protamine/citrate coacervates that is roughly an order of magnitude larger than that of the DNA droplets~\cite{jeon2018salt,sing2020recent} (see SI Sect.~4 for full details~\cite{SI}).

\subsection*{Adapting the Smoluchowski model for 2D droplet diffusion}
We seek to develop a model that can be quantitatively compared with our experimental results. To do so, it is helpful to first consider the classic Smoluchowski theory for collision-coalescence processes~\cite{smoluchowski1916drei,binder1976statistical,melzak1957scalar,leyvraz2003scaling}, which was developed for spherical droplets ($d_m=3$) diffusing over 3D space ($d_p=3$).
Denoting the droplet number density with mass $i$ by $n_i$, Smoluchowski’s coagulation equation describes the time evolution of $n_i$ through the following master equation:
\begin{equation}
\frac{\partial n_i}{\partial t}
= \frac{1}{2} \sum_{j=1}^{i-1} K_{i-j, j} \, n_{i-j} n_j
- \sum_{j=1}^{\infty} K_{i, j} \, n_i n_j .
\label{eq:masterEq}
\end{equation}
Here, $K_{i,j}$ is referred to as the ``collision kernel'', which describes the frequency with which a droplet with mass $i$ collides with a mass $j$ droplet. The first and second terms on the right-hand side represent, respectively, the increase in $n_i$ due to the coalescence of two smaller droplets, and the decrease in $n_i$ due to the coalescence of an $i$-droplet with other droplets, respectively.
$K_{i,j}$ can be estimated from a mean-field ‘diffusion to capture' analysis of the 3D diffusion equation, which gives:  
\begin{equation}
K_{i,j}^{\mathrm{3D}}=4\pi (R_i+R_j)(D(R_i)+D(R_j)), 
\label{eq:coagulationRate}
\end{equation}
where $R_i$ and $D(R_i)$ are the radius and diffusion constant of $i$-droplet. 
Summing Eq.~\ref{eq:masterEq} yields the following approximate equation for the total number of droplets, $N \equiv \sum_i n_i$~\cite{kang1986long,sholl1996late,leyvraz2003scaling}:
\begin{equation}
\frac{dN}{dt} = -\frac{1}{2} K_{\mathrm{eff}} N^2.
\label{eq:2body}
\end{equation}
The collision rate $K_{\mathrm{eff}}$ is constant with $N$, which is the result of assuming both the Stokes-Einstein relation ($D(R_i) \propto 1/R_i$) and low polydispersity ($R_i \approx R_j$).
Eq.~\ref{eq:2body} with 3D mass conservation ($N\langle R \rangle^3 = \mathrm{const}$) leads to the classic coarsening laws:
\begin{equation}
\langle R \rangle \propto t^{1/3} \text{,} \ \ N \propto t^{-1}.
\label{eq:3D3D}
\end{equation}

To adapt the Smoluchowski model for our problem, we must account for its ``2D-3D'' nature, i.e. with two-dimensional confinement ($d_p = 2$) of the droplets, but with mass still conserved in 3D ($d_m = 3$). 
$d_p = 2$ is enforced by analyzing the 2D diffusion equation to find the adjusted collision kernel:
\begin{equation}
K_{i,j}^{\mathrm{2D}}= 2\pi\frac{D(R_i)+D(R_j)}{\log[\ell/(R_i + R_j)]}, 
\label{eq:2d_Kernel}
\end{equation}
where $\ell$ is a large scale cutoff taken to be the typical droplet spacing, which scales as $\ell \propto N^{-1/d_p}=N^{-1/2}$. Due to 3D mass conservation, the denominator of the log function behaves as $R_i + R_j\approx 2\langle R \rangle \propto N^{-1/d_m}=N^{-1/3}$. The different $N$-scalings for these two length scales, which arise due to the mismatched dimensionality of diffusion and volume conservation, lead to a $\log N$ dependence in the collision kernel, $K_{\mathrm{eff}} = K_{\mathrm{eff}}(N)$, which differs from the classic solution, where $K_{\mathrm{eff}}$ is a constant.



Solving this formulation of the Smoluchowski model requires choosing a functional form for $D(R)$ relevant for a droplet diffusing on a 2D substrate. 
Given the hydrodynamic complexity of this geometry~\cite{goldman1967slow,pomeau2013brownian} and for analytical convenience, 
we assume a power-law model:
\begin{equation}
\frac{D(R)}{D_0} = \left(\frac{R_0}{R} \right)^\gamma, 
\label{eq:DRD0_2Dsubstrate}
\end{equation}
where $D_0$, $R_0$, and $\gamma$ are used as parameters to evaluate the experimental behavior.
Note that theoretical treatments of the Smoluchowski equation frequently rely on power-law collision kernels~\cite{kang1986long,sholl1996late,leyvraz2003scaling,meakin1990diffusion}. 

The solution then proceeds by assuming near-monodispersity, and inserting $K_{\mathrm{eff}}$ (Eq.~\ref{eq:2d_Kernel}) and $D(R)$ (Eq.~\ref{eq:DRD0_2Dsubstrate}) into Eq.~\ref{eq:2body}. In the long time limit, the asymptotic solution is
\begin{equation}
\langle R \rangle \propto \left(\frac{t/\tau_0}{\log (t/\tau_0)}\right)^{\frac{1}{\gamma + d_m}} \text{,} \ \ N \propto \left(\frac{t/\tau_0}{\log (t/\tau_0)}\right)^{-\frac{d_m}{\gamma + d_m}},
\label{eq:2D3D}
\end{equation}
where $\tau_0 \equiv R_0^2/D_0$. As the $\log$ factor is weak, it effectively follows $\nu=1/(\gamma+3)$ and $\mu=3/(\gamma+3)$. 
These expressions have previously been derived through Meakin's scaling arguments~\cite{meakin1990diffusion}. A more detailed expression, including the prefactors of Eq~\ref{eq:2D3D}, is provided in SI Sect.~5~\cite{SI}. 
These scaling exponents are characteristic of quasi-2D Brownian coarsening. If 2D confinement was accompanied by 2D mass conservation ($d_p=d_m=2$), as occurs for coalescing domains in a fluid membrane, both length scales, $\langle R \rangle$ and $\ell$, would scale as $N^{-1/2}$, and no $\log$ dependence would appear in Eq.~\ref{eq:2d_Kernel}. Such a ``2D-2D'' situation leads to a growth exponent of $\nu=1/(\gamma+2)$, yielding $\nu = 1/2$ and $1/3$ for Saffman–Delbrück ($\gamma \approx 0$) and Stokes–Einstein ($\gamma=1$) diffusion scaling, respectively (see, e.g., Ref.~\cite{komura2014physical}).


\subsection*{Comparison of the 2D-3D model and experiment}

\begin{figure}
\centering
\includegraphics[width=0.35\textwidth]{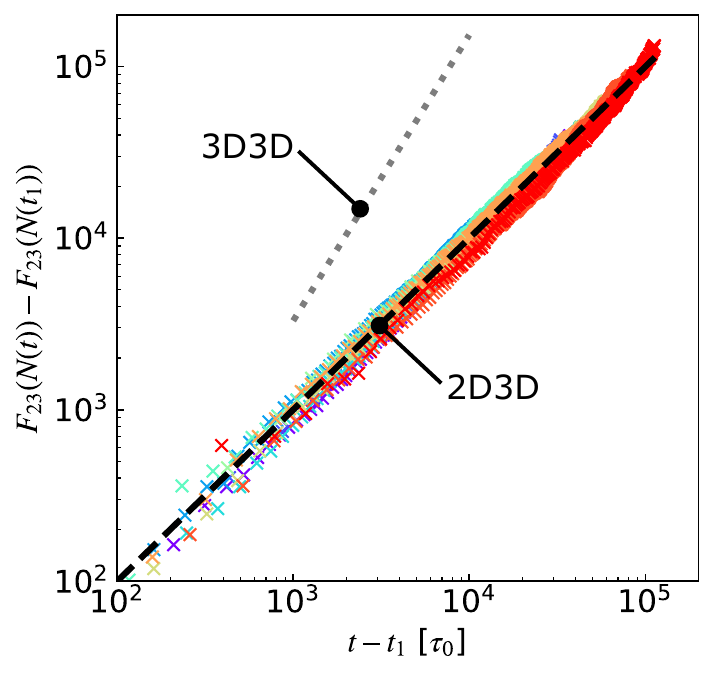}
\caption{{\bf Comparison of droplet number evolution between experiment and theory.} 
The time evolution of $N$ obtained from the experiment, after being substituted into the function in Eq.~\ref{eq:F23}, is shown as a function of time for different experimental trajectories. $t_1$ is selected as 60 min. 
All of the experimental data fall on the dashed black line, indicating that the data follow Eq.~\ref{eq:F23}. 
If the experimental data followed the 3D Brownian coarsening law, it would follow the slope indicated by the gray dotted line. 
Data points use the same color code as in Fig.~\ref{fig:fig2}.
}
\label{fig:fig4}
\end{figure}

Based on these theoretical considerations, we reconsider the experimental results. The observations of $\langle R \rangle \propto t^{0.2}$ and $N \propto t^{-0.6}$ (Figs.~\ref{fig:fig2}{\it A} and {\it B}) are roughly consistent with Eq.~\ref{eq:2D3D} when $\gamma \approx 2$ (given that the logarithmic time dependence is very weak). 
However, the comparison can be made considerably more precise by considering the exact solution of the model. 
The 2D-3D version of Eq.~\ref{eq:2body} does not admit a simple solution for $N(t)$,  but it is more tractable for the inverted form $t(N) \equiv F_{23}(N)$; the explicit form of $F_{23}$ is shown in SI Sect.~5~\cite{SI}.
For reference, in the standard 3D-3D case ($d_p=d_m=3$), the analogous function has the simple form $F_{33}(N)=2/K_{\mathrm{eff}}N$.
A benefit of the $F_{23}$ formulation is that it can be written in terms of a reference time, $t_1$:
\begin{equation}
F_{23}(N(t)) - F_{23}(N(t_1)) = t-t_1. 
\label{eq:F23}
\end{equation}
We set $t_1 = 60~\text{min}$, a point at which the droplets have fully sedimented. To compare experiments and theory we fix $\gamma=2$ and use $\tau_0$ as the only fitting parameter. 
This analysis allows us to perform confident analysis of very short timescales (i.e. small $(t-t_1)$), which considerably widens the dynamic range in the time domain, making the comparison with experiment much more stringent. 
The results of this analysis are shown in Fig.~\ref{fig:fig4}, where it can be seen that the experimental trajectories both collapse onto a single curve over three decades, and  precisely match the 2D-3D theory.
The agreement between experiments and our 2D-3D model on such a broad time scale highlights the breakdown of the classic $1/3$ law (also shown in Fig.~\ref{fig:fig4}).

To further validate these models, we evaluate the radius distributions by simulating the collision-coalescence dynamics of Brownian particles following the diffusion law in Eq.~\ref{eq:DRD0_2Dsubstrate} for various values of $\gamma$ (see Methods). 
By minimizing the mean squared error of the scaled distribution $f$ between the simulation (see Methods and SI Sect.~6~\cite{SI}) and experimental data, we find that $\gamma \approx 2.2$ yields the optimal fit (see SI Fig.S5). 
In Fig.~\ref{fig:fig3}{\it C}, the experimentally obtained $f$ is compared with the simulation results and the numerical solution of the Smoluchowski model for 2D diffusion (Eqs.~\ref{eq:DRD0_2Dsubstrate} and \ref{eq:2D3D}) with $\gamma = 2$. 
Explicit approximate forms of $f$, derived from the asymptotic behavior of the Smoluchowski equation at small and large $R$ (see Methods), are also displayed~\cite{sholl1996late, white2025solid, von_hofe2025multivalency}. 
These results show excellent agreement with the experimental data, notably outperforming the standard 3D-3D collision-coalescence model ($d_p = d_m = 3$, $\gamma=1$). 
While the 3D-3D case is strongly positively skewed, the 2D-3D case exhibits a nearly Gaussian profile with low skewness, demonstrating that the distribution $\rho$ is dramatically affected by the spatial dimensionality of the system.

\begin{figure}
\centering
\includegraphics[width=0.45\textwidth]{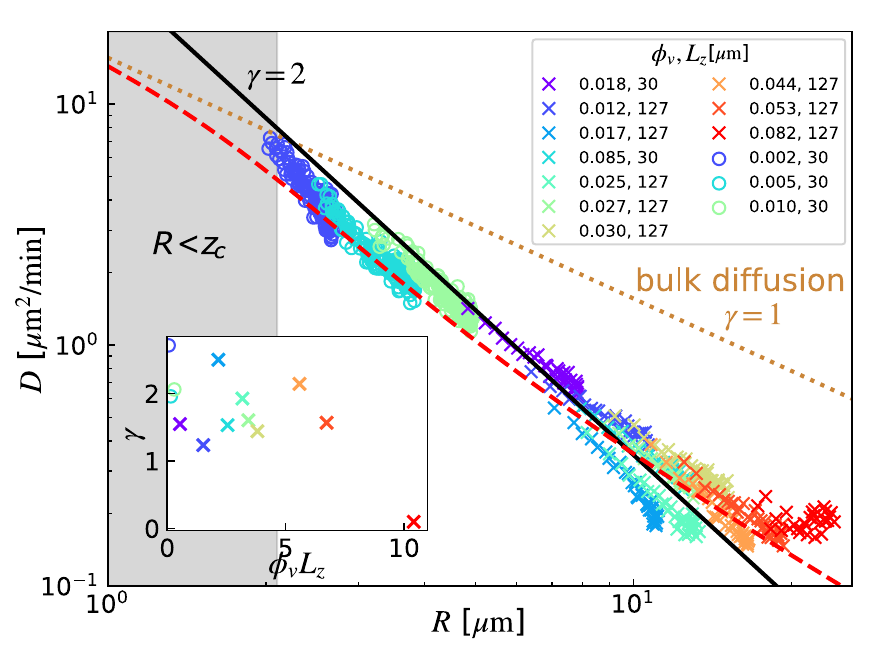}
\caption{{\bf Measured diffusion constant $D$ as a function of radius.} 
In addition to the trajectories used in the discussion so far (cross symbols), results for very dilute samples (open circles) are also shown. The dotted line in brown represents diffusion in bulk, predicted by the Stokes-Einstein law, with a slope of -1. The solid black line has a slope of -2. The red dashed line shows Eq.~\ref{eq:D||}, the theoretical prediction of the lateral diffusion coefficient of sedimented colloids undergoing vertical thermal motion next to a 2D substrate satisfying a no-slip boundary condition with respect to the solvent. The lack of data in the shaded region with $R<z_c$ is due to strong droplet diffusion in the z-direction, which hinders accurate particle tracking. The inset shows estimates of $\gamma$ for each experiment, plotted against the product of $L_z$ and $\phi_v$. 
}
\label{fig:fig5}
\end{figure}

\subsection*{Dependence of 2D diffusion on droplet size}

Finally, we examine whether the value of $\gamma$ inferred from droplet size statistics is consistent with independent measurements of the size-dependent diffusion constant, $D(R)$. We identified time intervals over which droplets of various radii did not coalesce, and calculated mean-square displacements (MSDs) from the trajectories over those intervals (see Methods). 
The MSDs grew linearly with time (see SI Fig.~S7~\cite{SI}), allowing unambiguous quantification of the diffusion coefficient $D$ and its dependence on $R$ over a range $5 - 20~\mu$m.
In addition, we supplemented the analysis with measurements done at very low $\phi_v$, permitting analysis of $D$ for droplets down to $2~\mu$m in radius. 
All the $D(R)$ results are shown in Fig.~\ref{fig:fig5}, and display a stronger decrease with $R$ then expected from the bulk diffusion (Stokes-Einstein) result, $D_{\text{bulk}} \propto 1/R$ ($\gamma = 1$).
Instead, the data show a rough agreement with our estimate of $\gamma \approx 2$ obtained from droplet size statistics.

We attribute the deviation of $D(R)$ from $D_{\text{bulk}}$ to hydrodynamic interactions between the droplets and the substrate.
Our confocal images demonstrate that the droplets are strongly sedimented, and so in close proximity to the substrate. 
The strength of sedimentation can be quantified through the gravitational length $z_c$. As noted in the previous section, gravitational sedimentation dominates ($R \gtrsim z_c$) above the critical radius $R_c \approx 2.1~\mu\mathrm{m}$, reinforcing the importance of sedimentation across the droplet size range analyzed. 
Accordingly, we model the mobility of droplets in the direction parallel to the substrate using hydrodynamic models that account for the increased drag on solid spherical particles diffusing near planar walls~\cite{goldman1967slow}.
Particularly, we use hydrodynamic estimates of the wall-induced mobility correction factor, $w_\parallel (h/R)$, where $h$ is the gap between substrate and sphere, $w_\parallel \rightarrow 1$ in bulk, and $w_\parallel \rightarrow 0$ indicates no diffusion. 
The diffusion constant is estimated from an average of $w_\parallel$ weighted by the thermal distribution of droplet height, $P(h)$:
\begin{equation}
D_\parallel = D_{\text{bulk}} \int_0^\infty w_\parallel\left(\frac{h}{R}\right) P(h) dh.
\label{eq:D||}
\end{equation}
$P$ is found from the Boltzmann factor associated with gravitational sedimentation: $P(h) \propto e^{-h/z_c}$.
We chose a functional form of $w_\parallel (h/R)$ that interpolates between a near-field ($h\ll R$) lubrication regime, and a far-field  ($h\gg R$)``Fax\'en'' limit~\cite{goldman1967slow,nguyen2004exact}.

The $D(R)$ values predicted from Eq.~\ref{eq:D||} capture the experimentally observed trend of $D(R)$ (Fig.~\ref{fig:fig5}), indicating that surface-induced drag plays a large role in determining droplet diffusion. 
That said, the value of $\gamma \approx 2$ that we estimated from $\langle R \rangle$ and $N$ (Fig.~\ref{fig:fig2}) is slightly steeper than the slope of the theoretical model. 
We attribute this deviation to factors that are not considered in the solid-sphere hydrodynamic models, such as the possibility of internal flow within the liquid droplets, molecular level droplet-substrate attractions, and/or non-spherical droplet shapes that might occur at large $R$ due to gravitational deformations~\cite{morse1993droplet,pomeau2013brownian}. 
Note that the mean droplet–substrate separation, $\langle h \rangle = \int h P(h)\,dh = z_c$, falls below $100\text{nm}$ for $R \gtrsim 5\ \mu\text{m}$, indicating that direct contact with  the substrate can become significant for the droplets of interest. 
Furthermore, for trajectories with larger $\phi_v$, the effect of gravity makes it increasingly difficult to prevent the droplets from sliding along the substrate; this was particularly pronounced in the trajectory with $(\phi_v, L_z)=(0.082, 127)$.

\section*{Conclusion}
In this study, we demonstrate through the combination of experiments, simulations, and theoretical analysis that confining droplet Brownian motion to 2D leads to a pronounced slowing of the growth of the mean radius and the number of droplets relative to the predictions of the classic Smoluchowski model for 3D Brownian coarsening. 
Specifically we find that the dynamics of $\langle R\rangle$ and $N$ are controlled by exponents of approximately 0.2 and -0.6, respectively, compared with the well known 1/3 and -1 values for the 3D case.
Furthermore, we show that the temporal evolution of the droplet size distribution obeys a time- and mass-independent scaling function with a nearly symmetric Gaussian-like shape.
These trends are quantitatively reproduced by a modified 2D-3D Smoluchowski theory that takes into account the mixed dimensionality of the system, where the liquid-phase volume is conserved in 3D, while the droplets diffuse in 2D.  

These findings provide a benchmark for interpreting and controlling droplet growth in many experimental and industrial settings where droplets undergo gravitational sedimentation onto a substrate. In particular, our framework predicts a specific, nearly symmetric droplet size distribution that is robust across variations in droplet volume fraction, cell thickness, and droplet chemistry, provided that droplet motion is governed by quasi-2D Brownian coalescence. Comparing experimental observations with this prediction can help researchers assess whether slow droplet growth can be explained by the experimental geometry alone or whether additional mechanisms, such as chemical reactions or active processes, need to be considered. Without accounting for this geometric effect, deviations from classical 3D Smoluchowski theory could be misinterpreted as evidence of anomalous droplet mobility or the presence of other coarsening mechanisms.

Although the classical 1/3 growth law has been reported in several \textit{in vitro} experiments on biomolecular condensates~\cite{munoz-gil2022stochastic, agarwal2022growth, chen2024fractal, berry2015rna, hochmair2022molecular}, some studies suggest that droplet growth slows down over longer timescales~\cite{von_hofe2025multivalency,wilken2023spatial,munoz-gil2022stochastic,sundararajan2026enzymatically,banerjee2024interplay,hochmair2022molecular}. The observation windows in these studies typically span a few minutes to an hour, whereas our measurements extend up to approximately 1,000 min, allowing us to test the robustness of the 2D-3D statistical framework over much longer timescales. It is worth noting that biomolecular condensates generally exhibit very low interfacial tension; consequently, unless Brownian motion is suppressed, Brownian coalescence tends to dominate over Ostwald ripening~\cite{berry2015rna,tateno2026diffusive}.

This study systematizes the dynamic statistics of droplet sizes during near-equilibrium phase separation in a single-component system under 2D confinement.
We anticipate that our results will serve as a reference point for future studies of more complex biomolecular condensate systems, including those involving multicomponent behavior, chemical reactions, or active motor-driven processes~\cite{berry2018physical,alberti2021biomolecular,pei2025transcription,chin2025dynamic}.
Furthermore, spatial constraints on droplet motion are common in biomolecular systems, including confinement of condensates by membranes or through interactions with filaments or DNA~\cite{setru2021hydrodynamic,morin2022sequence,mangiarotti2024biomolecular}. 
The theoretical framework we employ represents a synthesis of insights from statistical mechanics that were largely established by the end of the 20th century~\cite{smoluchowski1916drei,goldman1967slow,binder1976statistical, meakin1988scaling, steyer1991growth, sholl1996late, onuki2002phase, desai2009dynamics}, tailored specifically to modern experimental settings. Our results therefore help bridge the gap between classical theory and recent cutting-edge research on biomolecular condensates.

\section*{Acknowledgments}
This work was supported by the MRSEC Program of the National Science Foundation under Award No. DMR 2308708. M.T. was supported by a JSPS Overseas Research Fellowship (ID No. 202360006) and a Gordon and Betty Moore Foundation postdoctoral fellowship

\section*{Materials and Methods}

\noindent
\textbf{Experimental method.} 
DNA droplets were formed from DNA nanostars following established protocols~\cite{biffi2013phase,jeon2018salt}. Nanostar particles with programmable sticky ends were designed to undergo phase separation near room temperature. Samples were prepared at $37^\circ$C (melting temperature $T_m \approx 32^\circ$C) and then introduced into PAM- or PEG-coated flow cells with gap thicknesses of $L_z = 127$ or $30\mu\mathrm{m}$. The volume fraction $\phi_v$ was controlled with the nanostar concentration, and its temporal stability is confirmed in the SI Fig.~S1.
Imaging was performed using a confocal microscope employing a 10× objective and 3D time-lapse acquisition. Experiments began with a temperature quench to $27^\circ$C at time $t = 0$, 
Droplet positions and radii $(X,Y,R)$ were estimated from microscopy images using an automated analysis based on projected intensity profiles and threshold-based edge detection~\cite{tateno2026diffusive}. 
Details of particle design, sample preparation, imaging conditions, and analysis procedures are provided in SI Sects. 1 and 2.

\vspace{0.5\baselineskip}
\noindent
\textbf{Simulation method.}
We performed particle-based simulations of Brownian droplet coalescence using an overdamped Langevin framework~\cite{meakin1990diffusion,sholl1996late,wilken2024nucleation}. Droplet motion was governed by size-dependent diffusion, with $D(R) \propto R^{-\gamma}$, and thermal fluctuations satisfying the fluctuation–dissipation relation. The equations of motion were integrated using a forward Euler scheme with periodic boundary conditions.
Coalescence was implemented by merging overlapping droplets while conserving total volume. Initial configurations were generated from randomly distributed droplets with a prescribed size distribution and area fraction. Simulations were performed over a range of area fractions $\phi_a = 0.9$–$15\%$ and exponents $\gamma = 1$–$3$ to enable statistical comparison with experiments. Corresponding analyses to Figs.~\ref{fig:fig2} and \ref{fig:fig4} are presented in the SI, confirming consistency between simulation, experiment, and theoretical predictions. Full details of the numerical scheme, interaction model, and parameter choices are provided in SI Sect.~6.

\vspace{0.5\baselineskip}
\noindent
\textbf{Construction of radius distributions and comparison with theory.} 
From the droplet radii ${R}$ obtained at each time point and for each trajectory in both experiments and simulations, we constructed the radius distribution $\rho(R,t)$. The bin width was chosen adaptively such that the range of ${R}$ was divided into four intervals based on its standard deviation. The Smoluchowski-equation predictions shown for comparison were obtained from the numerical long-time behavior. Further details are provided in SI Sect.~5. 
The approximate closed-form of the scaling function $f$ that follows the asymptotic behavior of the Smoluchowski equation for small and large $z$ (solid black line in Fig.~\ref{fig:fig3}{\it C}) has a form of $f(z) \propto (Wz)^{\gamma+2} e^{-(Wz)^3}$ with $W=\Gamma(\gamma/3 + 4/3)/\Gamma(\gamma/3+1)$ ($\Gamma$: gamma function)~\cite{sholl1996late,white2025solid}.   
This form is obtained under assumptions of a 2D collision kernel and 3D mass conservation~\cite{white2025solid}. In Fig.~\ref{fig:fig3}{\it C}, for clarity of comparison, the non-experimental curves are shown with their amplitudes renormalized so that the peak values match those of the experiment.

\vspace{0.5\baselineskip}
\noindent
\textbf{Construction of radius-dependent diffusion coefficient.} 
The radius-dependent diffusion coefficient $D(R)$ was experimentally estimated by tracking the droplet positions and radii $(X,Y,R)$ for each trajectory. Specifically, droplet orbits were constructed over a time window from a reference time $t_0$ to $t_0 + t'$ ($t' = 15$ min, frame interval $\Delta t = 3$ min). Droplets in adjacent frames were paired by minimizing the displacement, provided that the difference in radius was within $R$. Trajectories for which no such pairing could be identified were excluded from the analysis.
From the mean-square displacement (MSD), we extracted the diffusion coefficient using $\mathrm{MSD} = 4Dt'$ at time $t_0$, and constructed $D(R)$, where $R$ is the mean droplet radius at $t_0$. The linear dependence of MSD on time is confirmed in the Supplementary Information.
To probe the Brownian motion of smaller droplets, we prepared three dilute samples with $\phi_v \approx 0.002$, $0.005$, and $0.01$, and confined them in a PAM-coated flow cell with a gap thickness of $L_z = 30,\mu\mathrm{m}$. High-speed imaging ($\Delta t = 10$ s, total duration ~5 h) was performed using an epi-fluorescence microscope (20× objective). From the MSD, we extracted $D(R)$ using a time shift of $t' = 1$ min.

\bibliographystyle{apsrev4-2}
\bibliography{biblio}

\clearpage
\onecolumngrid 

\begin{center}
  \textbf{\large Supplementary Information for \\ `Two-dimensional confinement governs the size evolution of in-vitro biomolecular droplets''}\\[0.5cm]
  Michio Tateno,$^{1}$ Youxing Xu,$^{2}$ Sam Wilken,$^{1,3}$ M. Cristina Marchetti,$^{2}$ and Omar A. Saleh,$^{1,2}$\\
  \small{\textit{$^{1}$Materials Department, University of California Santa Barbara, Santa Barbara, California 93106, USA}}\\
  \small{\textit{$^{2}$Physics Department, University of California Santa Barbara, Santa Barbara, California 93106, USA}}\\
  \small{\textit{$^{3}$Department Chemie, Johannes Gutenberg University, Mainz 55122, Germany}}
\end{center}
\vspace{0.5cm}

\setcounter{equation}{0}
\setcounter{figure}{0}
\setcounter{table}{0}
\setcounter{section}{0}
\setcounter{page}{1}
\makeatletter
\renewcommand{\theequation}{S\arabic{equation}}
\renewcommand{\thefigure}{S\arabic{figure}}
\renewcommand{\thetable}{S\arabic{table}}
\renewcommand{\thesection}{\arabic{section}} 

\renewcommand{\theHequation}{S\arabic{equation}}
\renewcommand{\theHfigure}{S\arabic{figure}}
\renewcommand{\theHtable}{S\arabic{table}}
\renewcommand{\theHsection}{S\Roman{section}}
\makeatother

\section{Sample preparation} 
X-shaped DNA nanostars were constructed following the designs of previous studies~\cite{biffi2013phase,jeon2018salt}. Specifically, four oligonucleotides, X1 through X4, were used to assemble particles with four double-stranded DNA arms, each of which carrying a sticky end with sequence~\texttt{CGATCG}. These arms drive phase separation by thermo-reversibly binding and dissociating at the target temperature of $27^{\circ}\mathrm{C}$ used for microscope observation. The melting temperature at the typical particle concentration ($20~\mu \text{M}$) was estimated as $32^{\circ}\mathrm{C}$. 
DNA oligonucleotides were synthesized by IDT with standard desalted purification, except for fluorescently labeled strands, which were purified by HPLC. Full sequences are shown in Table~\ref{tab:sequence}. The buffer consisted of 10 mM Tris–HCl (pH 7.4), which was maintained from annealing through microscope observation. The NaCl concentration was adjusted to 250 mM by adding it after the annealing step.

These samples were adjusted to an appropriate concentration $C$ in a PCR tube at $37^{\circ}\mathrm{C}$, a temperature above the melting point of the condensed phase, then introduced into a flow cell that was sealed by epoxy adhesives. The top and bottom glass substrates of the flow cell were previously coated with polyacrylamide (PAM) to prevent droplet adhesion~\cite{lau2009condensation}. Parafilm or thin PET film were used as spacers, resulting in a flow cell thickness of approximately $L_z = 127$ or $30$ $\mu\text{m}$, respectively. The sample was sealed with epoxy glue.

The flow cell was placed on a custom-built Peltier controlled stage~\cite{wilken2024nucleation} maintained at $27^{\circ}\mathrm{C}$, and mounted on a microscope. 
Imaging was performed primarily using confocal microscopy, with epi-fluorescence microscopy used for selected measurements (see Figs.~\ref{fig:protamine} and \ref{fig:msds}). 3D time-lapse imaging was initiated using a 10× objective lens; more imaging details can be found in the next section.

Most of the trajectories shown in the main text were obtained under the conditions described above, but for comparison, two were obtained in a system where H-shaped particles were added to flow cells with a PEG(Polyethylene glycol)-coated substrate ($M_w: 5,000$)~\cite{gidi2018efficient}. Details of this setup are provided in Ref~\cite{tateno2026diffusive}. Droplet pinning is almost entirely absent in the above PAM-coated flow cells, whereas a small degree of pinning was observed in PEG-coated flow cells, affecting only a few percent of droplets even at late times (see Supplementary Movies). We speculate that this difference arises primarily from the shorter polymer chains of PEG compared with PAM~\cite{lau2009condensation}, which may increase the likelihood of droplets coming into contact with exposed silane groups or impurities on the glass surface.

\begin{figure*}
\centering
\includegraphics[width=0.75\textwidth]{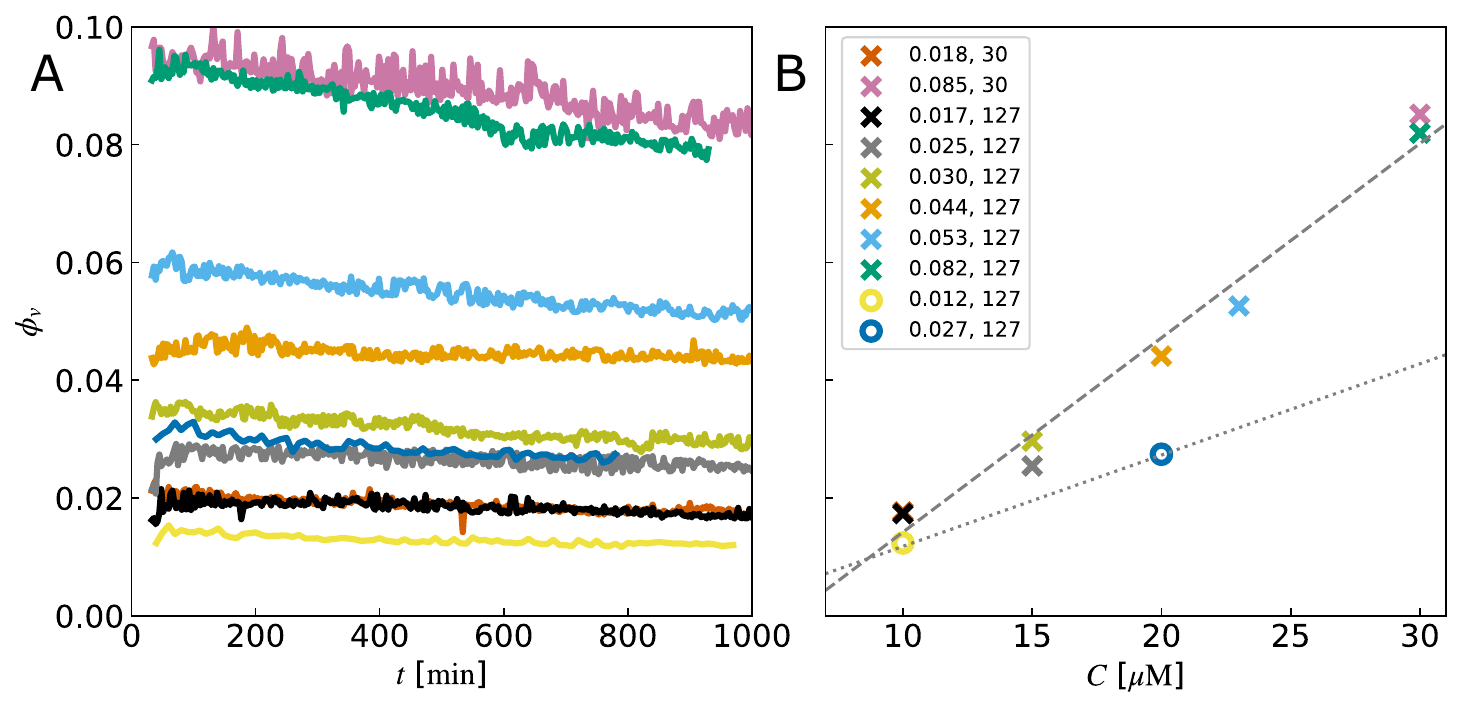}
\caption{{\bf Estimating dense phase volume fraction.} 
({\it A}) the volume fraction of dense phase $\phi_v(t)$ as a function of time for various trajectories. 
({\it B}) The mean values of $\phi_v(t)$ over $t>500~\text{min}$ are plotted as a function of concentration of DNA nanostars (X-shaped: crosses; H-shaped: circles). The dashed and dotted lines, representing the lever rule, serve as guides to the eye for the cases of X-shaped and H-shaped particles, respectively.
}
\label{fig:phiv}
\end{figure*}

The trajectories discussed in the main text are labeled by their respective volume fractions, $\phi_v$, and  sample cell thickness, $L_z$. As summarized in Fig.~\ref{fig:phiv}{\it A}, image analysis shows the time dependence of $\phi_v$ for each trajectory remains approximately constant throughout the observation period. To assign a representative value for each experiment, we calculated the time-average of $\phi_v$ over the steady-state regime ($t > 500$~min).

\begin{table}[h]
\centering
\caption{{\bf List of ssDNA sequences used for X-shaped nanostars.} Sticky-end sequences responsible for phase separation are highlighted in magenta. An asterisk (*) marks the location of fluorescent labeling. Approximately $10\%$ of oligos were labeled using either a Cy3 or Cy5 fluorophore.}
\label{tab:sequence}

\fontsize{12pt}{12pt}\selectfont 

\begin{tabular}{|c|l|}
\hline
\textbf{Name} & \textbf{Sequence (5' $\rightarrow$ 3')} \\
\hline
X1 & \texttt{\textcolor{magenta}{CGATCGA}CTACTATGGCGGGTGATAAAAACGGGAAGAGCATGCCCATCG} \\
\hline
X2 & \texttt{\textcolor{magenta}{CGATCGA}CGATGGGCATGCTCTTCCCGAACTCAACTGCCTGGTGATACG} \\
\hline
X3 & \texttt{\textcolor{magenta}{CGATCGA}CGTATCACCAGGCAGTTGAGAACATGCGAGGGTCCAATACCG} \\
\hline
X4 & /*/\texttt{\textcolor{magenta}{CGATCGA}CGGTATTGGACCCTCGCATGAATTTATCACCCGCCATAGTAG} \\
\hline
\end{tabular}
\end{table}

\section{Image acquisition and droplet-size estimation} 
Three-dimensional image acquisition was performed using a Nikon Eclipse Ti2 microscope equipped with a spinning disk confocal unit (CrestOptics X-Light V3). An air-immersion 10× objective lens was used, providing an in-plane resolution of $\Delta x = 0.66\ \mu\mathrm{m}$ with a total image size of $2048 \times 2048$ pixels. A $z$-stack consisting of 32 focal planes was acquired with a step size of $\Delta z = 2.6\ \mu\mathrm{m}$, covering a range sufficient to capture both the glass substrate and the sedimented droplets. 

Approximately $10\%$ of the type-$a$ particles were fluorescently labeled with either Cy3 or Cy5, and imaging was performed with 514 nm or 640 nm excitation lasers, respectively. 
The time interval between frames was set to $\Delta t = 3$ or $10 ~\mathrm{min}$.

\begin{figure*}
\centering
\includegraphics[width=0.9\textwidth]{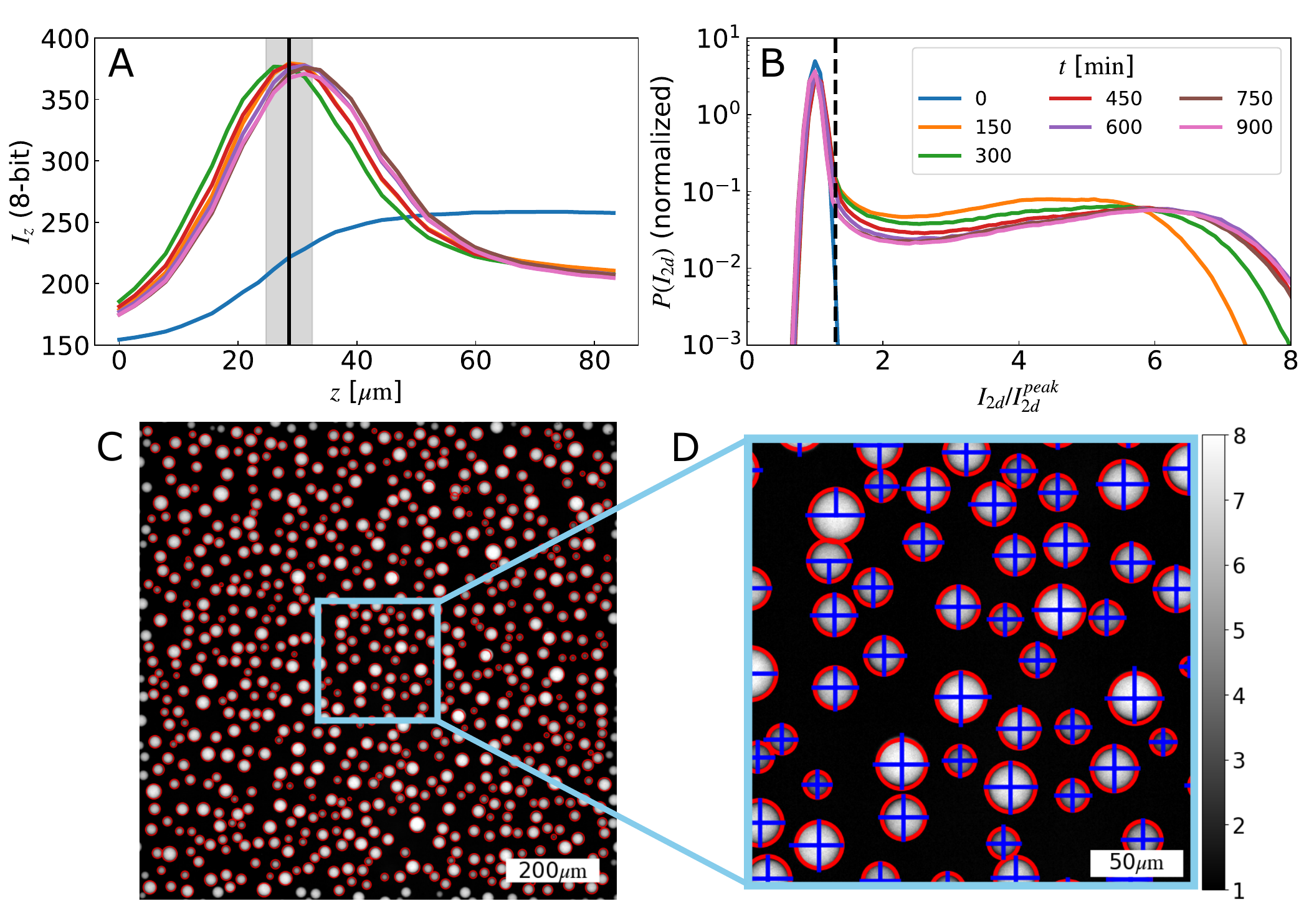}
\caption{{\bf Image acquisition and droplet-size estimation.} 
({\it A}) Vertical fluorescence intensity profiles $I_z$ at different times $t$, obtained by averaging the 3D confocal image over the \(xy\)-plane. The black solid line indicates the pixel position with maximum intensity, and the surrounding focal planes (gray shaded regime) are used for the 2D projected image $I_{2\mathrm{d}}$. 
({\it B}) The histogram of pixel intensities $I_{2\mathrm{d}}$ over all spatial positions $(x,y)$ is shown for various time points $t$. Horizontal axis is normalized such that the peak position is to be unity. The dashed line indicates the intensity threshold $I_{\mathrm{th}} = 1.3$ used for radius detection. 
({\it C}) Example of an image $I_{2\mathrm{d}}(x, y)$ ($t=450$min). Red circles denote detected droplet radii. Droplets close to the image edges are excluded from the analysis.
({\it D}) Zoomed-in view of {\it C}, showing blue lines that extend from detected intensity peaks to estimate droplet edges in four directions. The radius is determined by averaging the two shortest distances to threshold-crossing points obtained by linear interpolation. The grayscale colorbar is normalized intensity $I_{2\mathrm{d}}$. 
}
\label{fig:figS1}
\end{figure*}

Droplet sizes were estimated using an approach similar to Ref.~\cite{tateno2026diffusive}. From the four-dimensional image stack $I(x, y, z, t)$, the fluorescence intensity was averaged over the $xy$-plane at each $z$-slice to obtain the vertical brightness profile, $I_z$. Fig.~\ref{fig:figS1}{\it A} shows $I_z$ for various $t$. 
The focal plane $z_{\mathrm{max}}$ corresponding to the maximum $I_z$ was identified, and the variation of $z_{\mathrm{max}}$ over time was found to be minimal, remaining within a few pixels. A 2D projection image was constructed by summing three $z$-slices centered at $z_{\mathrm{max}}$ (see gray shaded region in Fig.~\ref{fig:figS1}{\it A}): $I_{2\mathrm{d}}(x, y, t) = \sum_{k = -1,0,1} I(x, y, z_{\mathrm{max}} + i,t)/I_0(t)$, where the normalization factor $I_0(t)$ was chosen to set the peak intensity of the histogram for $I_{2\mathrm{d}}$ over $x$ and $y$ to unity. This peak corresponds to the background (dark, droplet-free) pixels. An example is shown in Fig.~\ref{fig:figS1}{\it B}. 

The projected image was used to determine the droplet radius $R$: 
First, local maxima were identified via peak filtering, and their sub-pixel coordinates $\{\mathbf{r}_0 = (i_0, j_0)\}$ were refined using the first moment of intensity over a window containing the 8 nearest pixels. From each peak position, we extended straight lines in four directions, $\Delta \mathbf{r} = (\pm i, 0)$ or $(0, \pm i)$ ($i=1,2,3,...$), and searched for the point $\mathbf{r}^{*}$ at which the intensity $I_{2\mathrm{d}}(\mathbf{r}_0 + \Delta \mathbf{r})$ drops below a certain threshold value $I_{\mathrm{th}}$, using linear interpolation of $I_{2\mathrm{d}}$ (which allows us to determine $\mathbf{r}^{*}$ with sub-pixel resolution). $I_{\mathrm{th}}$ was chosen as 1.3 based on the shape of the intensity histogram of $I_{2\mathrm{d}}$, as illustrated by the dashed line in Fig.~\ref{fig:figS1}{\it B}. 

By following the above protocol, we typically identified four points $\{ \mathbf{r}^{*} \}$ with a similar distance of $|\mathbf{r}^{*} - \mathbf{r}_0|$ to the local maximum $\mathbf{r}_0$. We used the average values of the two shortest $\{ \mathbf{r}^{*} \}$ as the radius, $R$, of the particle at position $\mathbf{r}_0$. Examples of measured radii are shown in red circles in Figs.~\ref{fig:figS1}{\it C}. Droplets with a peak position within 32 pixels of the edges of the image were excluded from the analysis. As an alternate means of radius identification, we also tried fitting a 2D intensity profile around the peak, but this did not significantly change the results. 

The list of x-coordinates, y-coordinates, and radii of the droplet positions obtained in this way is denoted in the main text as $(X, Y, R)$.

\section{Identification of growth exponents}

\begin{figure*}
\centering
\includegraphics[width=0.65\textwidth]{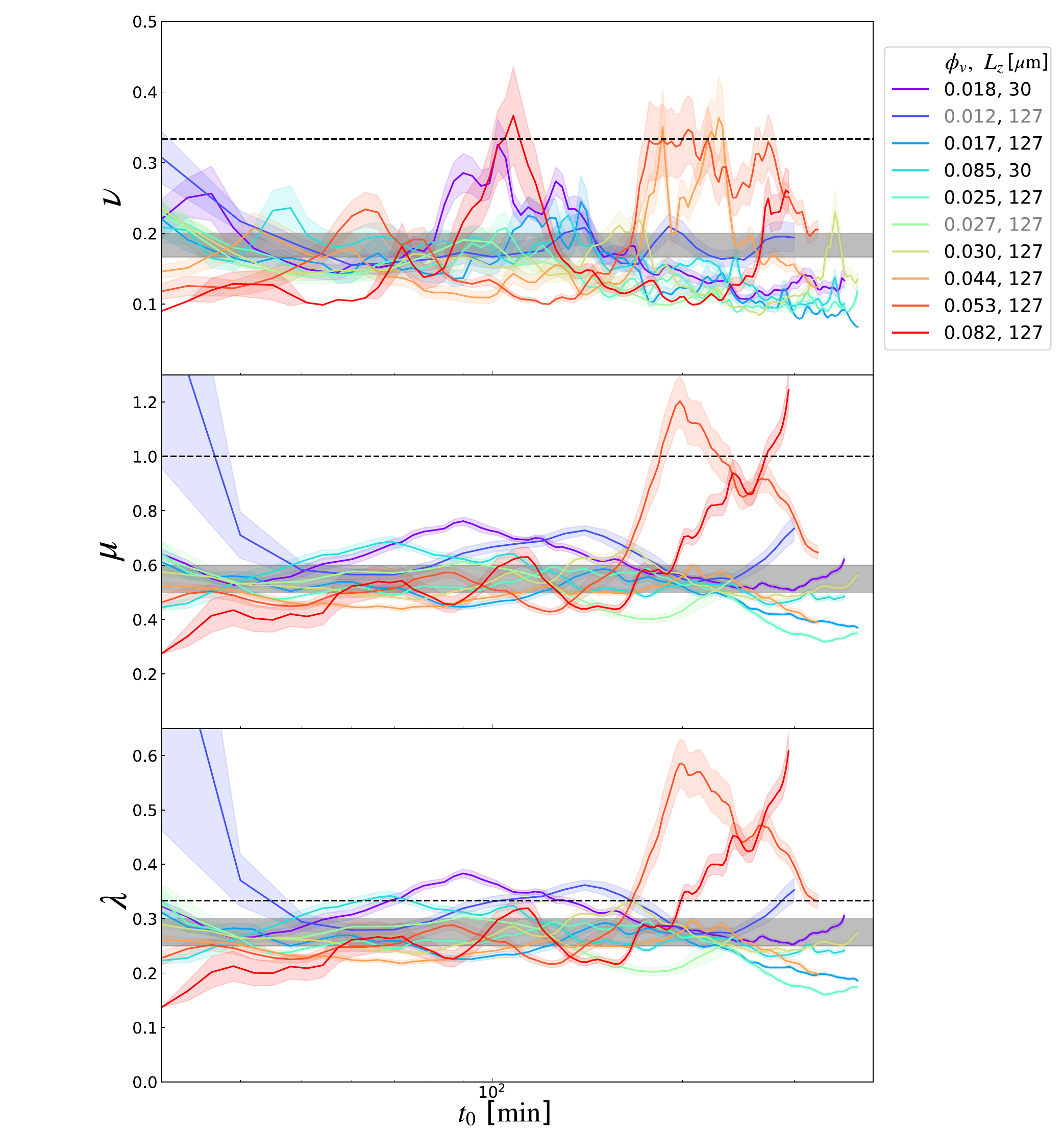}
\caption{{\bf Evaluation of growth exponents.} 
Time-dependent growth exponents $\nu(t_0)$ (top), $\mu(t_0)$ (center), and $\lambda(t_0)$ (bottom), evaluated over half-decade time windows starting at $t_0$, are shown for all experiments. These exponents characterize the time evolution of $\langle R \rangle$, $N$, and $\ell$, respectively. The shaded regions indicate the 95\% confidence intervals of the fits. The dotted lines represent the predictions of classical 3D theory. The gray shaded bands represent the predictions of our 2D–3D theory for the experimentally observed mobility scaling $D\propto R^{-\gamma}$ with $\gamma=2$–$3$ (specifically, $\nu=1/(3+\gamma)$, $\mu=3/(3+\gamma)$, and $\lambda=3/(6+2\gamma)$).}
\label{fig:exponents}
\end{figure*}

In the main text, the scaling exponents for the mean droplet radius $\langle R \rangle \propto t^{\nu}$, droplet number density $N \propto t^{-\mu}$, and characteristic droplet spacing $\ell \propto t^{\lambda}$ were roughly estimated as $\nu \approx 0.2$, $\mu \approx 0.6$, and $\lambda \approx 0.3$ from the slopes of the log–log plots (Figs.~2{\it A}–{\it C}). To substantiate these estimates, we perform a more detailed fitting analysis as follows.

In our experiments, $t=0$ is defined as the moment of the temperature quench. However, the early-time dynamics includes processes outside our primary interest, such as droplet formation in the bulk and subsequent sedimentation. To reduce the uncertainty associated with the choice of the initial time, we introduce a reference time $t_0$ and analyze the dynamics after $t_0$. For a power-law time dependence with exponent $k$, the differential equation $df/dt \propto f^{1-1/k}$ has the integrated form
$f(t)=[f(t_0)^{1/k}+C(t-t_0)]^k,$
where $C$ is a constant. We fit this expression directly to the experimental data in the original linear space, fixing $f(t_0)$ to its measured value and treating $C$ and $k$ as fitting parameters.
To examine the dependence of the estimated exponents on the choice of $t_0$, we perform fits over half-decade time windows, $[t_0,\sqrt{10}t_0]$, while systematically varying $t_0$. The resulting time-dependent exponents, $\nu(t_0)$ for $f=\langle R\rangle$, $\mu(t_0)$ for $f=N^{-1}$, and $\lambda(t_0)$ for $f=\ell$, are shown in Figs.~\ref{fig:exponents}({\it A})–({\it C}), respectively.

Despite variations among experimental trajectories, the estimated exponents are broadly consistent with the predictions of our 2D–3D theory for the experimentally observed mobility scaling $D\propto R^{-\gamma}$ with $\gamma=2$–$3$ (specifically, $\nu=1/(3+\gamma)$, $\mu=3/(3+\gamma)$, and $\lambda=3/(6+2\gamma)$). At late times, some experiments with larger total droplet volumes ($\propto \phi_v L_z$) exhibit substantial deviations from the theoretical predictions. 
 These deviations likely arise from a slight tilt of the flow cell, which, along with the influence of gravity, causes larger droplets ($R \gtrsim 10\,\mu\mathrm{m}$) to drift downwards along the glass surface.

The estimated exponents for $\langle R\rangle$ also exhibit greater scatter around the theoretical predictions than those for $N$ (or equivalently, $\ell=1/\sqrt{N}$). This difference likely reflects the greater sensitivity of $\langle R\rangle$ to measurement uncertainties: estimating the mean radius requires accurate determination of individual droplet sizes, which can be affected by image resolution and the image-analysis algorithm. In contrast, determining $N$ primarily relies on identifying droplet centers through peak detection, making it relatively robust against such uncertainties.

\section{Electrostatic coacervates}

\begin{figure*}
\centering
\includegraphics[width=0.95\textwidth]{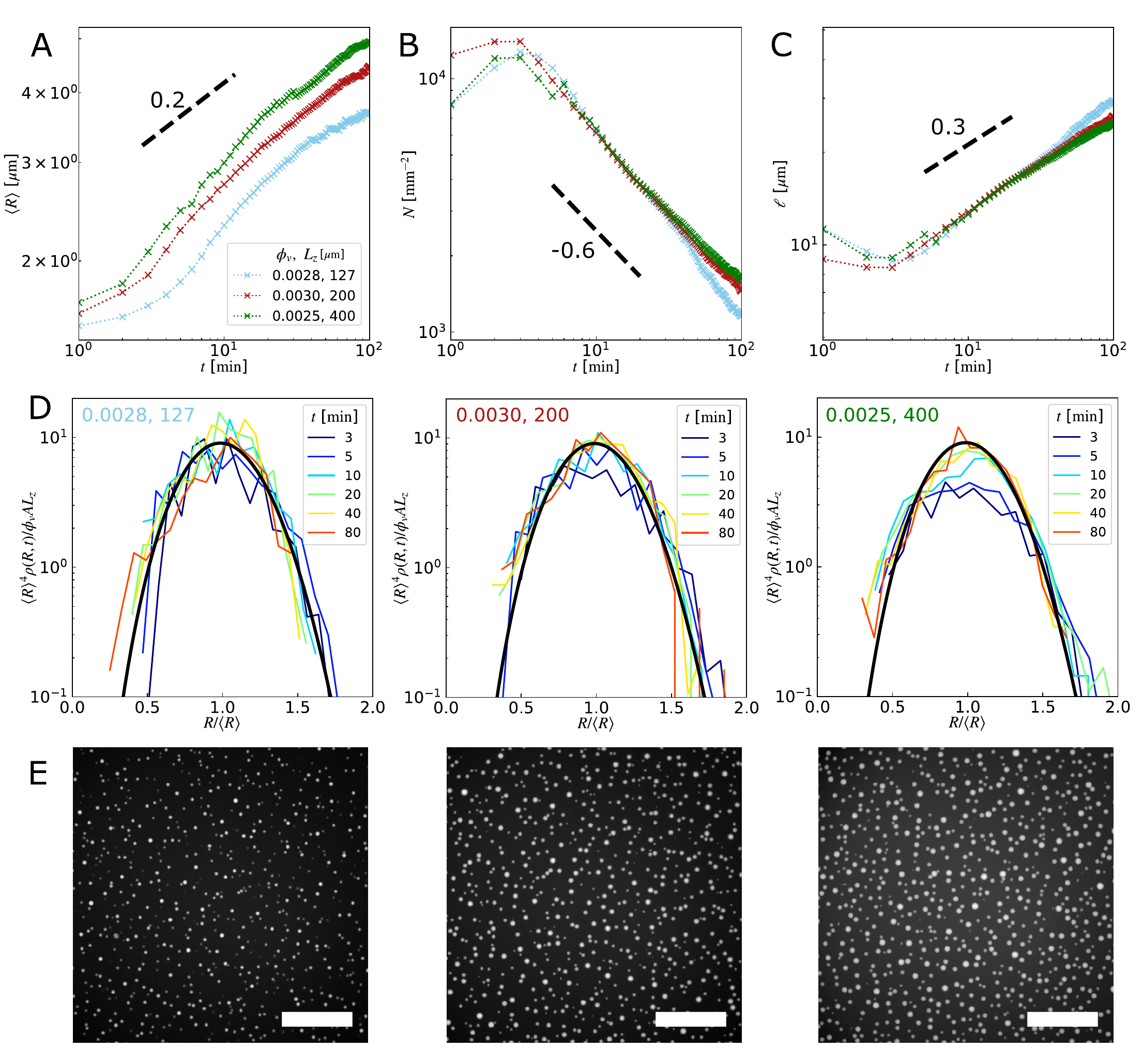}
\caption{{\bf Growth dynamics of electrostatic coacervates.}
Results of the various droplet size statistics for protamine/citrate droplets are shown for three conditions of ($\phi_v$, $L_z$): 
({\it A}) Mean radius $\langle R \rangle$, 
({\it B}) number of droplets per area $N$, 
({\it C}) characteristic length of droplet spacing $\ell$. 
The dashed slopes indicate the prediction of power-law exponents based on the 2D-3D Smoluchowski model. 
({\it D}) Dynamic scaling of droplet size distributions for various time points. The solid black curves are an approximate solution of the 2D-3D Smoluchowski equation (see Methods for the actual form). 
({\it E}) Examples of droplet patterns. Micrographs at $t=40$ $\mathrm{min}$ are shown. Scale bar: 100 $\mu \mathrm{m}$. The results for ($\phi_v$, $L_z$)=(0.0028, 127), (0.0030, 200) and (0.0025, 400) are shown from left to right. 
}
\label{fig:protamine}
\end{figure*}

Complex coacervates of protamine and citrate~\cite{kim2019upper} were prepared in an aqueous solution containing final concentrations of $4.5\text{ mg/mL}$ protamine sulfate (from salmon, Sigma-Aldrich), $4.0\text{ mg/mL}$ anhydrous trisodium citrate (Spectrum Chemical), $1.0\text{ mg/mL}$ Pluronic, and $50\ \mu\text{M}$ rhodamine.
The mixture was incubated at $45\ ^\circ\text{C}$ (a temperature above the upper critical solution temperature, $T_m \approx 37\ ^\circ\text{C}$) to obtain a homogeneous single-phase solution. This solution was then introduced into a flow cell coated with PAM and subsequently transferred to the microscope stage at $30\ ^\circ\text{C}$ to induce liquid–liquid phase separation. More specifically, to prevent heterogeneous nucleation on the glass substrate (which could subsequently lead to the pinning of droplets) the sample was drawn into a plastic pipette at room temperature and held for approximately 10-15 seconds; it was then introduced into the flow cell only after phase separation had been initiated. Parafilm ($L_z = 127\ \mu\text{m}$) and PET film ($L_z = 200$ or $400\ \mu\text{m}$) were used as spacers, and the chamber was sealed with epoxy glue. Due to the fast dynamics (shown below) compared to DNA droplets, imaging was performed using wide-field epi-fluorescence microscopy with a $20\times$ objective at intervals of $\Delta t = 1\text{ min}$, rather than confocal microscopy. The image size was $1608^2$ with pixel size $\Delta x = 0.33 {\mu \mathrm{m}}$. 

Figures~\ref{fig:protamine}{\it A}-{\it C} show the temporal evolution of the mean droplet radius $\langle R \rangle$, droplet number density $N$ and characteristic length of droplet spacing $\ell$, for a typical cell gap ($L_z = 127~\mu\mathrm{m}$). All quantities follow power-law scaling with exponents nearly identical to those observed for the DNA droplets ($\approx 0.2$, $-0.6$ and $0.3$, respectively). 
The primary difference from the DNA droplet system is that these scaling regimes emerge at much earlier times, within a few minutes. This is mainly because the mass density difference $\Delta \rho$ between the dense and dilute phases is roughly an order of magnitude larger than that for DNA droplets~\cite{jeon2018salt,sing2020recent}, resulting in rapid gravitational sedimentation of the droplets onto the bottom substrate. 
Note that due to optical resolution limits, the accuracy of the measured radius is reduced at early times, particularly when $\langle R \rangle \lesssim 1.5~\mu\mathrm{m}$ ($\approx 4-5\text{ pixels}$). In contrast, the detection of the droplet number $N$ relies solely on local-peak filtering and is therefore far less susceptible to such sizing uncertainties. This likely explains why $N$ exhibits a well-developed power-law decay starting from earlier times, compared to $\langle R \rangle$.

Two analogous experiments repeated with thicker gaps of $L_z = 200$ and $400~\mu\mathrm{m}$ likewise showed that sedimentation completed within approximately $10\text{ min}$ and yielded similar scaling exponents. 
Furthermore, Fig.~\ref{fig:protamine}{\it D} presents the droplet size distributions analyzed via dynamic scaling. Consistent with Fig.~3{\it C} in the main text, data across different conditions (see Fig.~\ref{fig:protamine}{\it E} for the typical droplet patterns) and time points collapse onto a single master curve that agrees well with the asymptotic prediction of our 2D-3D Smoluchowski coagulation theory. In the case of $L_z = 400 \mu \mathrm{m}$, the slow convergence toward the master curve is primarily due to the large gap length, which leads to a longer settling time. 
These results confirm that the statistical laws governing droplet growth discussed in the main text are system-agnostic and remain robust up to at least $100\text{ min}$. On longer timescales, however, additional effects other than droplets' 2D Brownian motion, such as droplet pinning to the substrate, material adsorption at air-bubble and epoxy-glue interfaces, and gravity-driven droplet drift became pronounced. Extending stable observations to $1000\text{ min}$, comparable to the DNA system, would require further careful optimization of the experimental setup to suppress these effects.

\section{2D-3D Smoluchowski theory}

\noindent 
{\bf An overview of original Smoluchowski's theory}:
Smoluchowski’s coagulation theory describes the time evolution of cluster number density with mass $i$, $n_i$ through the following master equation~\cite{melzak1957scalar}:
\begin{equation}
\frac{\partial n_i}{\partial t}
= \frac{1}{2} \sum_{j=1}^{i-1} K_{i-j, j} \, n_{i-j} n_j
- \sum_{j=1}^{\infty} K_{i, j} \, n_i n_j .
\label{eq:masterEq}
\end{equation}
Here, $K_{i,j}$ is a rate constant, often referred to as the ``collision kernel'', which describes the frequency at which an $i$-cluster coagulates with a $j$-cluster. The first and second terms on the right-hand side represent the increase in $n_i$ due to the coalescence of two smaller clusters, and the decrease in $n_i$ due to the coalescence of an $i$-cluster with other clusters, respectively.

Taking the sum over $i$ in Eq.~\ref{eq:masterEq}, the total number of clusters, $N := \sum_i n_i$ is 
\begin{equation}
\frac{d N}{d t} = -\frac{1}{2} \left(\sum_{i,j} K_{i, j} \frac{n_{i}}{N} \frac{n_{j}}{N}\right)N^2 \approx -\frac{1}{2} K_{\text{eff}} N^2.
\label{eq:N2}
\end{equation}
This approximation is valid if the cluster size distribution is peaked around the mean value. 
Using the continuous size distribution $\rho(R)$, $K_{\text{eff}}$ can be estimated as 
\begin{equation}
K_{\text{eff}} \approx \int K(R,R') \rho(R) \rho(R') dR dR'. 
\label{eq:Keff}
\end{equation}
For the standard Brownian kernel $K_{i,j}^{\mathrm{3D}}=4\pi (R_{i}+R_{j})(D(R_i)+D(R_j))$ with the Stokes-Einstein relation $D(R)=k_B T/6 \pi \eta R$, we have $K_{\text{eff}} = \frac{1}{2}(1 + \langle R\rangle \langle R^{-1}\rangle) K_{s}$ where $K_{\rm s}=\frac{8k_{\rm B} T}{3 \eta}$. Using numerical results for typical self-similar distributions for $\rho(R)$, it is found that $K_{\text{eff}}$ differs from the case where $K$ is approximated as constant $K_s$ by only a few percent. The solution of Eq.~\ref{eq:N2} is given by 
\begin{equation}
\frac{1}{N(t)} - \frac{1}{N(t_0)} = \frac{K_{\text{eff}}}{2} (t -t_0),
\label{eq:N2Eq2}
\end{equation}
which asymptotically follows $N(t) \approx 2/K_{\text{eff}} t$ for large $t$. 
Since $\langle R(t) \rangle$ obeys the 3D mass conservation of $N \langle R \rangle^3 =$ const, we obtain $\langle R(t) \rangle \propto t^{1/3}$.

\noindent 
{\bf A modified Smoluchowski theory for sedimented droplets}:
We consider the collision kernel for 3D spherical clusters (droplets) undergoing Brownian motion on a 2D substrate (i.e., $d_p=2, d_m=3$). More specifically, we assume that clusters sediment within the sample chamber with height $L_z$ and form quasi-2D patterns. The volume fraction of clusters $\phi_v$ can be written as $\phi_v = 4\pi N \langle R \rangle^3/3L_z$, where $N$ is the total number of clusters {\it per area} and $\langle R \rangle$ is the mean radius of clusters.  

We denote the number density of $i$-clusters around a $j$-cluster by $n_{i,j}(\bm r,t)$, where $\bm r$ is the relative position vector measured from the center of mass of the $j$-cluster. Since we consider 2D diffusion, $n_{i,j}$ is defined as the number of $i$-clusters per unit area and has units of [number]/[$\mathrm{m}^2$]. The time evolution of this density is governed by the diffusion equation, $\partial_t n_{i,j}(\bm r,t) = -\nabla\cdot\bm j_{i,j}$ with 
relative flux $\bm j_{i,j}=-(D_i+D_j)\nabla n_{i,j}$, where $D_i=D(R_i)$. We adopt the steady-state approximation, $\partial_t n_{i,j}\simeq 0$, and assume rotational symmetry around the $j$-cluster. The diffusion equation then reduces to the following 2D angle-symmetric Laplace equation, 
\begin{equation}
\nabla^2 n_{i,j}
=\frac{1}{r}\frac{d}{dr}\left(r\frac{dn_{i,j}}{dr}\right)=0.
\label{eq:2d_laplace}
\end{equation}
We then apply the ‘diffusion to capture' boundary conditions, specifically $n_{i,j}(r)=0$ at $r=R_i+R_j$ (since droplets at that position will immediately coalesce and be removed), and that $n_{i,j}$ approaches bulk number density $n_i$ at large distances; this gives
\begin{equation}
n_{i,j}(r) = n_{i} \frac{\log [r/(R_i + R_j)]}{\log [r_{\text{cut}}/(R_i + R_j)]},
\label{eq:2d_diff}
\end{equation}
where $r_{\text{cut}}$ is a cutoff distance needed to close the solution (preventing a logarithmic divergence). 
Using the relation $K_{i,j} n_i n_j = n_j \int_{r=R_i + R_j} {\mathbf j}_{i,j} \cdot d{\mathbf s}$, we have
\begin{equation}
K_{i,j}^{\mathrm{2D}}= 2\pi \frac{D(R_i)+D(R_j)}{\log[r_{\text{cut}}/(R_i+R_j)] }. 
\label{eq:2d_Kernel}
\end{equation}
$r_{\mathrm{cut}}$ typically corresponds to the characteristic center-of-mass distance between clusters; we set it as $r_{\text{cut}} = N^{-1/2}$. The denominator in the log term is approximated as $R_i + R_j\approx 2\langle R \rangle = 2 (3\phi_v L_z/4\pi N)^{1/3} \propto N^{-1/3}$. These different $N$-scalings for the two length scales lead to a $\log N$ dependence of the collision kernel. In comparison, in a ``2D-2D'' system (where $d_p=d_m=2$), both $r_{\text{cut}}$ and $\langle R \rangle$ scale as $N^{-1/2}$; thus, while a logarithm appears in the solution of the diffusion equation, it carries no $N$ dependence.

As discussed in the main text, and in keeping with the complexity of droplet transport near a surface~\cite{goldman1967slow,pomeau2013brownian}, we assume a power-law model of $D$ vs.~$R$,
\begin{equation}
\frac{D(R)}{D_0} = \left(\frac{R_0}{R} \right)^\gamma, 
\label{eq:DRD0_2Dsubstrate}
\end{equation}
where $D_0$, $R_0$, and $\gamma$ are used as parameters to evaluate the experimental behavior. This form has been shown to be useful for analyzing the Smoluchowski equation~\cite{kang1986long,sholl1996late,leyvraz2003scaling,meakin1990diffusion}.

To get a solution for $N$ in a simple algebraic form, we scale Eq.~\ref{eq:N2} by the length scale $R_0$ and the time scale $\tau_0 := R_0^2/D_0$, leading to the following equation: 
\begin{equation}
\frac{dN}{dt} = -\frac{\alpha N^{2+\gamma/3}}{\log(\beta N^{-1/6})}, 
\label{eq:2D-3D_Nt}
\end{equation}
where 
$$
\alpha = 2\pi (\frac{4\pi}{3\phi_v L_z})^{\gamma/3} \langle R\rangle \langle R^{-1}\rangle, 
$$
and $\beta = (4\pi/3\phi_v L_z)^{1/3}$. 
The last correction factor $\langle R \rangle \langle R^{-1} \rangle$ is associated with the polydispersity of cluster size; 
this factor only changes the estimate of coarsening rate by a few percent (numerical results: $\langle R \rangle \langle R^{-1} \rangle \approx 1.08$). 
The solution is given by
\begin{equation}
F_{23}(N(t)) - F_{23}(N(t_0)) = t-t_0
\label{eq:t_t0_F23}
\end{equation}
with 
\begin{equation}
F_{23}(N) = \frac{3}{\alpha (3+\gamma)} N^{-(3+\gamma)/3} \left[-\frac{1}{6} \log N + \log \beta -\frac{1}{2(3+\gamma)} \right].
\label{eq:F23}
\end{equation}
The asymptotic behavior for the long time limit is 
\begin{equation}
N = \left( \frac{2\alpha (3+\gamma)^2}{3} \frac{t}{\log t} \right)^{-\frac{3}{3+\gamma}}. 
\label{eq:N_tlogt}
\end{equation}
Finally, we reach 
\begin{equation}
\langle R \rangle = \left((3+\gamma)^2 \phi_v L_z \frac{t}{\log t} \right)^{\frac{1}{3+\gamma}}. 
\label{eq:N_tlogt}
\end{equation}
These expressions coincide with the scaling argument by Meakin~\cite{meakin1990diffusion}.

\section{Simulation method}
To quantitatively evaluate the Brownian-coalescence processes observed in experiments, we compared them with particle-based simulation results. We employ the over-damped Langevin equation for Brownian droplets with positions $\mathbf r_n (t)$ and radii $R_n$ ($n=1, 2, ..,N$)~\cite{meakin1990diffusion,sholl1996late,wilken2024nucleation}: 
\begin{equation}
-\zeta(R_n) \frac{d\mathbf r_n}{dt} = \bm{f}^{\rm int}_n + \bm{f}^{\rm rand}_n.
\label{eq:langevin}
\end{equation}
Here, $\bm{f}^{\rm int}_{n}=-\sum_m (\partial/\partial {\mathbf r}_n)U(r_{nm})$ is the force acting on particle $n$ ($U$: interparticle potential; $r_{nm}=|{\mathbf r}_m-{\mathbf r}_n|$). $\zeta$ is the viscous friction constant, which relates to the diffusion constant $D$ through the Stokes-Einstein relation $k_B T / \zeta = D$. To examine the correspondence with experimental results, we consider a power-law dependence between $D$ and $R$, i.e., 
\begin{equation}
\frac{D(R)}{D_0} = \left(\frac{R_0}{R}\right)^{\gamma}, 
\label{eq:DR}
\end{equation}
where $R_0$ and $D_0$ are the reference radius and diffusion constant, respectively. The random force $\bm{f}^{\rm rand}_n$ satisfies the fluctuation-dissipation relation with white noise: $\langle \bm{f}^{\rm rand}_n \rangle = \bm{0}$ and $\langle f^{\rm rand}_{ni}(t) f^{\rm rand}_{mj}(t') \rangle=2k_{\rm B}T \zeta(R_n) \delta_{nm}\delta_{ij}\delta(t-t')$. We scaled Eq.~\ref{eq:langevin} using $R_0$ and $D_0/R_0^2$ as length and time scale, and evolved it under the forward Euler method with a time step of $\Delta t=1.0\times10^{-2}$ and periodic boundary conditions. 


To prepare the initial conditions, we randomly placed $N$ particles in a two-dimensional square domain of length $L_x$, where the particle radii were sampled from a normal distribution with a mean $R_n=1$ and a $20\%$ standard deviation. To remove overlaps between particles, we first relaxed the system without noise and coalescence for $t=10$ using a repulsive potential: $U=-k(R_n + R_m - r_{nm})^2/2$ (with $k=10$) for $R_n + R_m > r_{nm}$, and $U=0$ otherwise. Using this resulting configuration as the initial state ($t=0$), we simulated the dynamics of Brownian coagulation over a time of $t=1000$.
More specifically, at every time step, we performed clustering for particle pairs $(n, m)$ that satisfy $R_n + R_m > r_{nm}$. Particles belonging to the same cluster $\mathcal{C}_i$ were merged into a single particle with a position ${\mathbf r_i} = \sum_{n \in \mathcal{C}_i} R_n^3 {\mathbf r_n}/\sum_{n \in \mathcal{C}_i} R_n^3$ and a radius $R_i = (\sum_{n \in \mathcal{C}_i} R_n^3)^{1/3}$. Through this procedure, the total droplet mass (the three-dimensional volume $\sum_n R_n^3$) is conserved. We computed 50 independent trajectories for different initial area fractions $\phi_a = \pi R_0^2 N/L_x^2 = 0.9, 1.9, 3.7, 7.5, \text{ and } 15\%$ and various values of $\gamma \ (= 1.0, 1.25, \dots, 3.0)$ to perform statistical analysis on the particle sizes. The system size was set to $L_x = 1024$. In the 3D case, we repeated the above protocol in a cubic box with system size $L_x=256$ and volume fraction $\phi_v=0.1$.

\section{Other supplementary figures}

\begin{figure}
\centering
\includegraphics[width=0.55\textwidth]{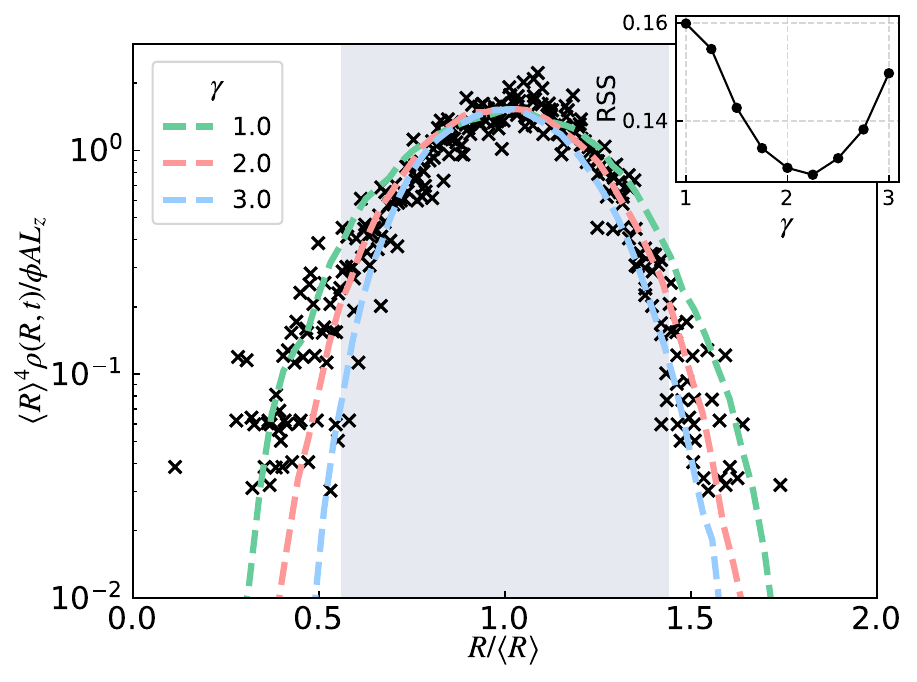}
\caption{{\bf $\gamma$ dependence of the scaled radius distribution.} 
The scaling functions of the radius distribution obtained by the 2D particle-based simulation model are shown for different $\gamma$ (lines) together with the experimental results (points). The inset shows the residual sum of squares (RSS) between the simulation results and experimental data as a function of $\gamma$. The RSS is evaluated on a linear-log plot within the gray-shaded region.
}
\label{fig:gamma_rho}
\end{figure}

\begin{figure*}
\centering
\includegraphics[width=0.99\textwidth]{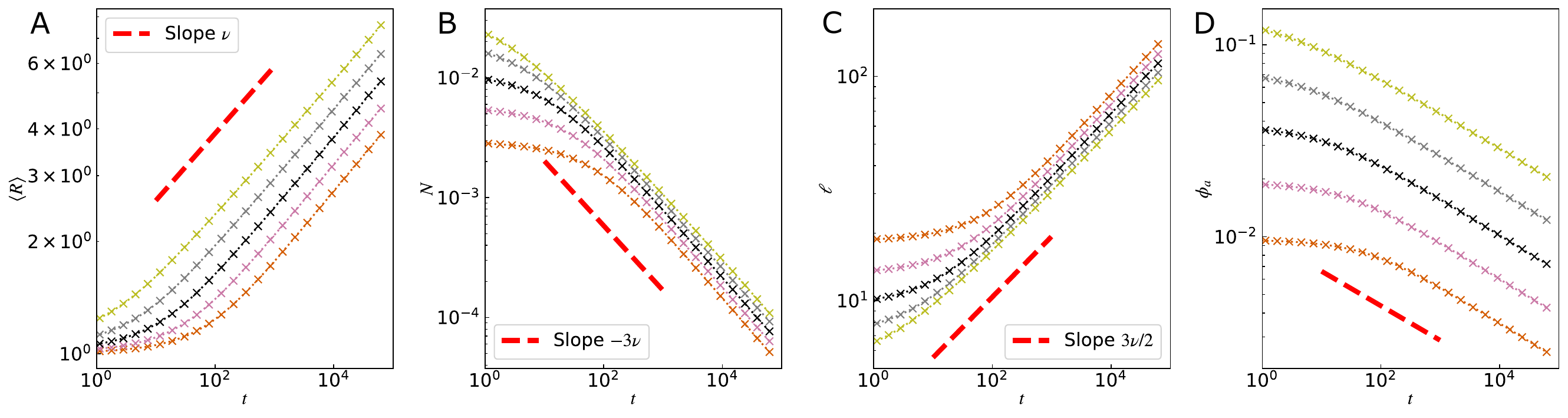}
\caption{{\bf Simulation results for various droplet size statistics.} 
({\it A}) Mean radius $\langle R \rangle$ ({\it B}) number of droplets per area $N$ ({\it C}) characteristic length of droplet spacing $\ell$ ({\it D}) droplet area fraction $\phi_a$. The dashed lines show the theoretical prediction for the slopes at $\nu=0.18$.
}
\label{fig:sim_yoko}
\end{figure*}

\begin{figure}
\centering
\includegraphics[width=0.9\textwidth]{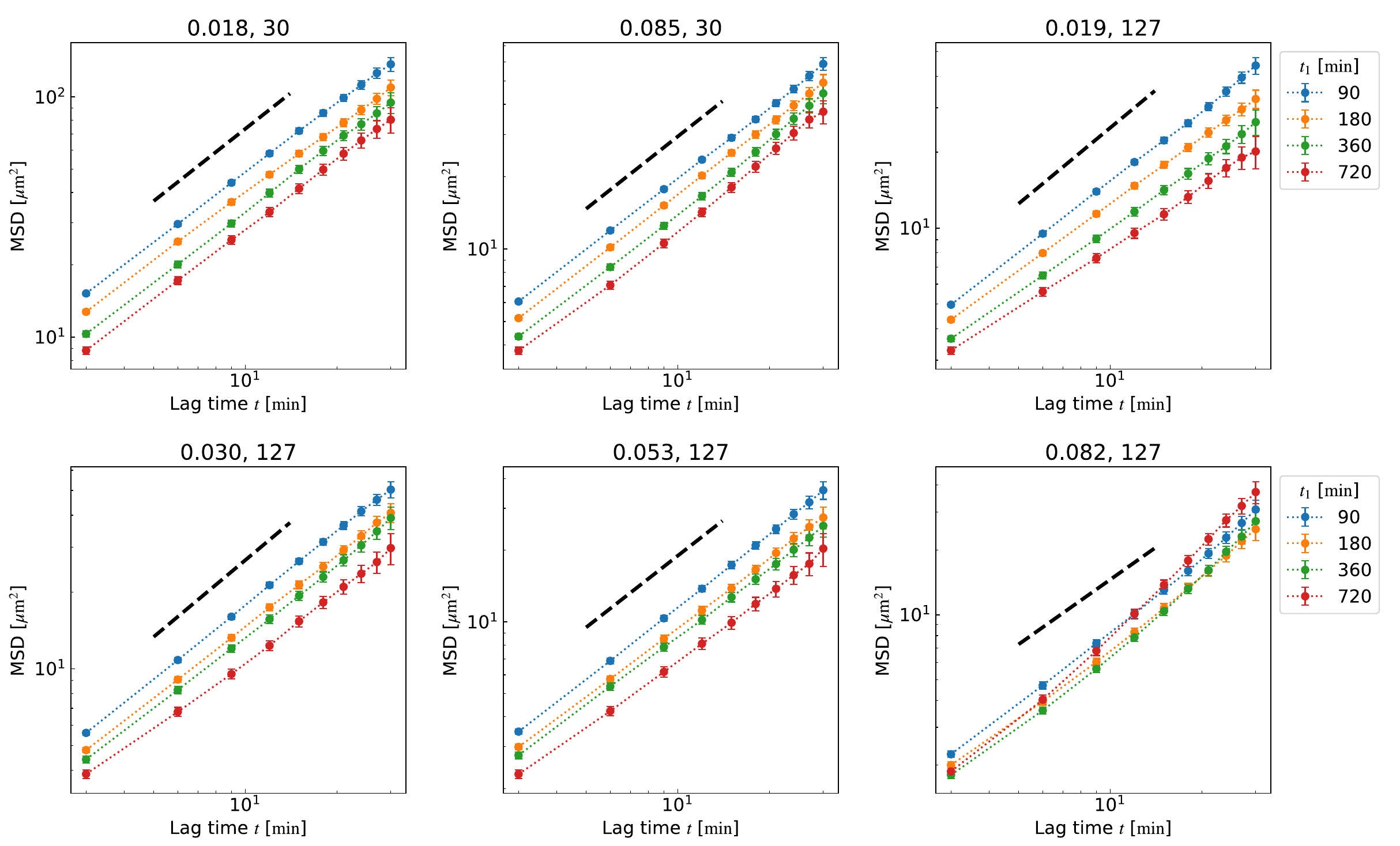}
\caption{{\bf Mean square displacement.} 
The mean square displacements (MSDs) for various trajectories are shown for four different reference times, $t_1$. The MSDs increase linearly with time, consistent with diffusive dynamics. The dashed line indicates the linear reference (slope 1). The  increase at later times for the MSDs at high volume fraction $(\phi_v, L_z) = (0.082, 127)$ is due to the resulting very large droplet sizes, which causes the droplets, under the influence of gravity, to appreciably slide downwards on only slightly tilted flow cells.
}
\label{fig:msds}
\end{figure}

Additional statistical analyses and simulation results are provided to support the experimental observations. Fig.~\ref{fig:gamma_rho} details the optimization of the scaling exponent $\gamma$ and the reproduction of droplet growth laws through simulations. 
Fig.~\ref{fig:sim_yoko} shows simulation results for various droplet size statistics, which reproduces the experimental results in the main text (Fig.2). 
The mean square displacements of droplet trajectories under various conditions are presented in Fig.~\ref{fig:msds}.

\end{document}